\documentclass[11pt,a4paper]{article}
\usepackage[margin=23mm]{geometry}
\usepackage{fontspec,graphicx,amsmath,booktabs,caption}
\usepackage{tabularx,array}
\usepackage[authoryear,round]{natbib}
\usepackage[hidelinks,unicode]{hyperref}
\usepackage{url,float}
\hypersetup{pdftitle={CitrusFSPM: a dynamic functional-structural model of satsuma mandarin linking organ microclimate to fruit growth, rind strain and freeze injury},pdfauthor={Sun Woo Chung}}
\IfFontExistsTF{texgyretermes-regular.otf}{\setmainfont{texgyretermes}[Extension=.otf,UprightFont=*-regular,BoldFont=*-bold,ItalicFont=*-italic,BoldItalicFont=*-bolditalic]}{\IfFontExistsTF{TeX Gyre Termes}{\setmainfont{TeX Gyre Termes}}{\IfFontExistsTF{Times New Roman}{\setmainfont{Times New Roman}}{}}}
\IfFontExistsTF{texgyreheros-regular.otf}{\setsansfont{texgyreheros}[Extension=.otf,UprightFont=*-regular,BoldFont=*-bold,ItalicFont=*-italic,BoldItalicFont=*-bolditalic]}{\IfFontExistsTF{TeX Gyre Heros}{\setsansfont{TeX Gyre Heros}}{\IfFontExistsTF{Arial}{\setsansfont{Arial}}{}}}
\newcommand{\degC}{\ensuremath{^{\circ}\mathrm{C}}}
\newcommand{\Fref}[1]{Fig.~\ref{#1}}
\newcommand{\Tref}[1]{Table~\ref{#1}}
\newcommand{\model}{CitrusFSPM}
\newcolumntype{L}{>{\raggedright\arraybackslash}X}
\begin{document}
\begin{flushleft}
{\sffamily\bfseries\LARGE CitrusFSPM: a dynamic functional--structural model of satsuma mandarin linking organ microclimate to fruit growth, rind strain and freeze injury\par}
\vspace{1em}
{\large Sun Woo Chung\textsuperscript{1,2,3}\par}
\textsuperscript{1}Department of Horticulture, Chonnam National University, Gwangju 61186, Republic of Korea\\
\textsuperscript{2}Interdisciplinary Program in IT-Bio Convergence System, Chonnam National University, Gwangju 61186, Republic of Korea\\
\textsuperscript{3}Institute of Agricultural Science \& Technology, Chonnam National University, Jeonnam-, Gwangju 61186, Republic of Korea\\
Correspondence: \href{mailto:sunwchung@jnu.ac.kr}{sunwchung@jnu.ac.kr}
\end{flushleft}

\section*{Abstract}
Fruit on one citrus tree share carbon and water but differ in microclimate, and weather hazards act on individual organs. Functional--structural plant models resolve this scale but hardly exist for citrus. \model{}, an hourly model of a young unpruned ‘Miyagawa Wase’ satsuma mandarin tree, is described and examined. It traces radiation to each leaf and to 24 surface cells of each fruit, solves leaf and fruit energy balances, and couples biochemical gas exchange, organ carbon pools and xylem transport to a biophysical fruit water and dry-matter balance, a rind-strain index and an assay-based freeze-injury module. Two fruit transport coefficients were fitted to published fruit dry mass; the other parameters were transferred or assumed. Peel temperatures of fruit on one tree differed by 3.7~\degC{} at the same hour, and a cooling experiment gave an expected death of 21 of 138 leaves at $-7.8$~\degC{}. Comparison with observations not used for fitting located three structural limits. Fruit held 8\% dry matter against 13--15\% observed and never shrank in the daytime, because xylem water potential stayed above $-0.07$~MPa. Fruit growth had no sink limit: trees with 27, 16 and 5 fruit produced similar fruit carbon, in fruit of 189, 325 and 891~g. On winter nights leaves averaged within 0.3~\degC{} of air temperature under the windy gridded forcing. The rind-strain index measured the relative growth rate of newly set fruit. The model is an organ-resolved framework for citrus; its fruit sink, water relations and canopy microclimate require cultivar-specific measurements.

\noindent\textbf{Keywords}\quad \textit{Citrus unshiu}, functional--structural plant model, organ energy balance, fruit water balance, crop load, freeze injury, rind strain

\section{Introduction}
Fruit on a satsuma mandarin (\textit{Citrus unshiu} Marc.) tree share one supply of carbon and water but not one environment. The weather recorded outside the canopy describes neither the light intercepted by a particular leaf nor the energy absorbed by a particular fruit, and a leaf adjusts its photosynthetic capacity over weeks when its exposure changes \citep{yu2014}. Weather hazards act on the same organ scale. Summer radiation heats exposed fruit surfaces above air temperature \citep{konno2024}, splitting follows changes in tree water status and fruit growth \citep{splitting,cronje2013,li2025}, and winter freezes kill leaves, shoots and flushing buds according to their hardening and developmental stage \citep{yelenosky1985,yamada87,nakagawa}. Temperature also shifts flowering, fruit set and fruit growth of evergreen fruit trees \citep{lim2021,phenology}. Fruit size and composition are nevertheless predicted mostly from weather records by statistical or machine-learning models \citep{kimheo2024,kim2026fructose}, which describe a tree or an orchard block and not the organ that experienced the event.

Functional--structural plant models (FSPMs) represent the three-dimensional arrangement of organs together with the physiological processes that this arrangement modifies. In a dynamic FSPM the structure itself develops as a result of those processes \citep{vos2010,louarn2020}. Dynamic architectural models and FSPMs exist for peach, apple, kiwifruit, mango and grapevine \citep{allen2005,costes2008,cieslak2011,boudon2020,zhu2018}, and a recent review of fruit-tree models lists no citrus FSPM \citep{grisafi2022}. Citrus has been modeled with lumped models of phenology, carbon balance and yield \citep{benmechlia1989,bustan1999}, with static leaf-resolved canopies for radiative transfer \citep{stuckens2009}, and with a single-fruit model of temperature and quality development \citep{orangeoptics}. The only dynamic citrus FSPM found in the survey for this study is ORASIM, an agent-based model of a growing orange tree in which metamers and roots acquire and exchange carbon and water \citep{qu2012b,qu2012a}. As published, ORASIM uses an empirical light response with a canopy-level shading term and represents neither organ energy balance nor fruit water relations.

Process-based fruit models describe growth as the balance of xylem and phloem inflow, transpiration and respiration \citep{fishman,genard2007}. Such models have been embedded in whole-plant models. QualiTree simulates fruit size, dry-matter content and sugars for the fruiting units of peach and apple trees \citep{lescourret2011,rahmati2018}, V-Mango follows individual mango fruit on a developing architecture \citep{boudon2020}, GrapevineXL couples berry water and dry-matter balances to whole-vine carbon and water fluxes at an hourly step \citep{zhu2019,yang2023}, FruitCropXL extends that approach to other fruit crops \citep{zhu2024fruitcropxl,bell2025}, and a tomato plant model carries a biophysical model of each fruit \citep{baldazzi2013}. The published descriptions of these models do not include an energy balance of the individual fruit. Fruit temperature has been resolved for single fruit and for fruit positions in three-dimensional canopies \citep{saudreau2007,saudreau2011,poncedeleon2021,nordey}, but not together with fruit growth on a developing tree. Fruit-scale models, such as a model of blueberry fruit that relates carbon and water fluxes to endogenous abscisic acid \citep{chung2025qpb}, take the state of the plant as given. Rind mechanics have not been represented in a whole-tree model.

Cold injury has a long modeling history outside FSPMs. Dynamic models of frost hardiness and freeze damage were developed for forest trees, cereals, grapevine buds and walnut \citep{leinonen1996,kellomaki1995,chuine2001,bergjord2008,ferguson2011,charrier2018}, a crop model of orange includes freeze damage \citep{benmechlia1989}, and the freeze risk of satsuma mandarin has been indexed from the hours of cool weather that precede a freeze \citep{ebel}. These approaches use air temperature and act on populations of organs or on whole plants \citep{charrier2015,charrier2026}. Organ temperature during a freeze follows from an energy balance \citep{leuning1988,turrell1962}, hardiness changes with acclimation, deacclimation and carbohydrate status \citep{yu2017,jun2025}, and short exposures to low temperature depress photosynthesis and trigger protective responses in evergreen subtropical species \citep{chung2022avocado,lee2025tea}. Within FSPMs, frost damage has been represented once, as a function of daily minimum air temperature that acts on the survival and leaf biomass of whole plants of an alpine herb \citep{devries2024}. No FSPM of a fruit tree resolves freeze injury by organ or passes its consequences through the tree structure.

Here \model{}, an hourly dynamic FSPM of an unpruned young ‘Miyagawa Wase’ satsuma mandarin tree, is described and examined. To our knowledge it is (i) the first dynamic FSPM of satsuma mandarin and the first citrus FSPM to resolve ray-traced radiation, energy balance and biochemical gas exchange for individual leaves and fruit; (ii) the first tree FSPM in which the energy-balance temperature of each fruit, resolved from its position in a growing canopy, is coupled hourly to a biophysical fruit water and dry-matter balance and to whole-tree carbon and water status, with a rind-strain index driven by the simulated fruit water dynamics; and (iii) the first FSPM of a fruit tree in which freeze injury is decided for individual leaves, shoots and buds and is propagated through the tree topology to gas exchange, flowering sites and the tree carbon balance. The literature survey behind these statements and the closest earlier models are summarized in \Tref{tab:models}, Supplementary Note~S1 and Supplementary Tables~S1 and~S2. The statements are deliberately narrow. They concern what the model resolves and couples and make no claim about its predictive skill. The injury step is an empirical dose--response taken from freezing assays, the fruit model has no sugar or acid metabolism, and the simulated quality-related traits are fruit size, fresh and dry mass, dry-matter content, peel temperature and rind strain. Two fruit transport coefficients were fitted to published fruit dry masses, and all other parameters were transferred from the literature or assumed. The model was then examined in four ways: scenario experiments on organ temperature, winter cooling, irrigation and crop load; comparison with published observations that were not used for fitting; local sensitivity analysis of the leaf and fruit modules; and repetition of published runs on a second computer.

\begin{table}[tbp]
\caption{\textbf{Closest earlier models and the features that distinguish \model{}.} Entries follow the cited descriptions; n.d., not described in the cited sources; n.a., not applicable. The survey protocol, search dates and further models are given in Supplementary Note~S1 and Supplementary Tables~S1 and~S2.}\label{tab:models}
\footnotesize
\setlength{\tabcolsep}{3pt}
\begin{tabularx}{\linewidth}{@{}>{\raggedright\arraybackslash}p{24mm}>{\raggedright\arraybackslash}p{15mm}>{\raggedright\arraybackslash}p{21mm}>{\raggedright\arraybackslash}p{23mm}>{\raggedright\arraybackslash}p{25mm}>{\raggedright\arraybackslash}p{15mm}L>{\raggedright\arraybackslash}p{9mm}@{}}
\toprule
Model & Crop & Architecture & Radiation on organs & Fruit model & Fruit energy balance & Cold injury & Step\\
\midrule
ORASIM \citep{qu2012b,qu2012a} & Orange & Dynamic 3D; metamer and root agents & Beam geometry with a canopy-level sunlit probability & Fruit number and dry mass & No & No & 0.5--1 h\\
L-PEACH \citep{allen2005,dasilva2011} & Peach & Dynamic 3D & Individual leaves & Dry mass; xylem water potential from a hydraulic circuit & No & No & Hour to day\\
QualiTree \citep{lescourret2011,rahmati2018} & Peach, apple & Fruiting units; architecture prescribed & Fruiting units & Water, dry matter and sugars & No & No & Day\\
V-Mango \citep{boudon2020} & Mango & Dynamic 3D & Branch-scale light availability & Water, dry matter, sugars and acids & No & No & Day\\
GrapevineXL \citep{zhu2018,zhu2019,yang2023} & Grapevine & 3D & Ray tracing, individual leaves & Water and dry matter \citep{fishman}; sugar & No; air temperature & No & Hour\\
FruitCropXL \citep{zhu2024fruitcropxl,bell2025} & Apple, grapevine & 3D, static or dynamic & Ray tracing & Biophysical fruit module coupled to plant carbon and water & n.d. & No & Hour\\
Fruit temperature in crowns \citep{saudreau2011,poncedeleon2021} & Apple, grape & Static 3D & Fruit surface elements & None & Yes & No & Sub-daily\\
Evolutionary FSPM \citep{devries2024} & \textit{Dianthus} & Dynamic 3D & n.d. & n.a. & n.a. & Plant-level function of daily minimum air temperature & Day\\
Citrus crop model \citep{benmechlia1989} & Orange & None & None & Empirical growth and maturation & No & Crop-level freeze damage & Day\\
\model{} (this study) & Satsuma mandarin & Dynamic 3D & Ray tracing, individual leaves and 24 surface cells per fruit & Water and dry matter \citep{fishman} with elastic turgor & Yes & Leaf, shoot and bud; assay-based; propagated through topology & Hour\\
\bottomrule
\end{tabularx}
\end{table}

\section{Materials and methods}
\subsection{Model overview}
\model{}~0.1.0 was implemented in Julia with the Virtual Plant Laboratory packages for plant graphs, geometry and ray tracing \citep{VPL}. Its design follows whole-plant models that couple a biophysical fruit model to a shared plant carbon and water status \citep{zhu2018,zhu2019}, and adds organ energy balances, a rind-strain index and freeze injury (\Fref{fig:model}). The model retains organ identities, supporting shoots and attachment positions as the canopy develops. Direct and diffuse radiation intersect the three-dimensional canopy, living leaves exchange carbon dioxide and water with the air, sugars and starch are tracked by organ, and changes in the canopy feed back on the next light calculation. The sub-models are summarized below. Their equations and numerical settings are given in Supplementary Methods, and all parameter values with their sources in Supplementary Table~S3. Of the 101 entries of that table, two were fitted here, 12 rest on measurements of the cultivar in other trees or conditions, 39 were transferred from other cultivars, species or contexts, 41 were assumed and seven are numerical settings.

\subsection{Tree structure, growth and development}
The simulation starts from an unpruned grafted nursery tree (‘Miyagawa Wase’ on trifoliate orange) with 76~g dry mass \citep{yano2018}, a 0.475~m scion axis and 25 mature leaves. A first flush of three shoots is initiated when the sum of daily mean temperature above 7.6~\degC{} reaches 109~\degC~d after planting, the budburst thresholds reported for the cultivar \citep{phenology}. Each shoot flushes again after a thermal interval transferred from sweet orange \citep{cifuentes2017} and then bears one terminal successor, and one additional subterminal successor on shoots formed in an earlier calendar year. Shoot length and node number depend on the season of emergence \citep{mizuta1998} and one leaf forms at each node. A shoot is created only when trunk soluble sugar can pay its initial structure, reserves and growth respiration; an unpaid shoot is not retried.

For newly formed leaves, accumulated hourly air temperature above 8~\degC{} determines potential expansion up to 150 degree-days. Actual expansion requires payment for new structure and growth respiration. The assumed ceiling of 31.86~cm$^2$ per leaf is the area of an ellipse with the mean blade length and width of the cultivar \citep{ko}. The two thermal limits and the area ceiling are model inputs. Mature nursery leaves retain their starting areas. Photosynthetic capacity is constant from leaf emergence, declines linearly between 700 and 730 days and the leaf is shed at 730 days; these ages are assumed. Stems and roots grow toward a structural target and afterward at a potential rate within fixed seasonal windows.

\subsection{Radiation, leaf energy balance and gas exchange}
Hourly total and diffuse photosynthetically active radiation (PAR) are traced through the leaf mesh from the hourly sun direction and from 48 sky patches of uniform radiance, with 2,000 direct and 2,000 diffuse rays per waveband. Thirty PAR bands and 46 near-infrared bands use leaf reflectance and transmittance measured on sweet orange \citep{stuckens2009,gausman1970}. The tree stands alone and no ground reflection is included. Wood and fruit do not shade leaves in the leaf calculation, whereas the fruit calculation accounts for leaves, wood, petioles and neighboring fruit.

Each living leaf solves a steady-state energy balance in every hour,
\begin{equation}
R_{\mathrm{abs}}+\varepsilon_l\left(L_{\downarrow}+L_{\uparrow}\right)-2\varepsilon_l\sigma T_l^4-g_H\left(T_l-T_a\right)-\lambda E=0,\label{eq:leaf}
\end{equation}
where $R_{\mathrm{abs}}$ is absorbed PAR and near-infrared radiation, $L_{\downarrow}$ and $L_{\uparrow}$ are the downward and upward longwave irradiances of the weather record, $\varepsilon_l=0.95$, $T_l$ and $T_a$ are leaf and air temperature, $g_H$ is a forced and free convective conductance that depends on wind speed and leaf width \citep{leuning1995}, and $\lambda E$ is the latent heat of transpiration. Longwave irradiance is not reduced by neighboring foliage and the wind speed of the weather record is applied without attenuation. Leaves therefore differ in temperature through absorbed shortwave radiation, leaf size and transpiration only.

Net assimilation follows the biochemical model of \citet{farquhar1980} with the temperature responses and the parameter values reported for citrus leaves by \citet{fan2026}, which were measured on another citrus species. Stomatal conductance is obtained by numerical maximization of assimilation minus transpiration divided by a marginal water cost \citep{cowan1977}, is bounded between a minimum and a maximum, and is reduced linearly between leaf water potentials of $-0.4$ and $-2.5$~MPa. Leaf respiration uses a $Q_{10}$ of 2. The solved leaf temperature enters assimilation, stomatal conductance, transpiration and respiration. Atmospheric CO$_2$ was 420~$\mu$mol~mol$^{-1}$ in all simulations, including those driven by weather of 1999--2000. Photosynthetic capacity does not respond to light history or to carbohydrate status.

\subsection{Carbon pools, transport and respiration}
Each vegetative organ holds structural carbon, soluble sugar $S_i$ and starch. Organs exchange sugar with a single phloem pool,
\begin{equation}
L_i=G_i\left(\frac{S_i}{M_i}-f_C\,C_p\right),\label{eq:loading}
\end{equation}
where $L_i$ is net loading (g~C~h$^{-1}$, positive toward the phloem), $G_i$ an exchange conductance and $M_i$ a concentration scale, both proportional to structural carbon, $f_C=0.4$ the carbon fraction of sugar, and $C_p$ the phloem sugar concentration (g~g$^{-1}$ water). The common $C_p$ is solved in every sub-step so that the summed loading of vegetative organs equals the net sugar import of all fruit, as in the whole-plant formulation of \citet{zhu2019}. Phloem pathway resistance is not represented. Within an organ, respiration and export are paid first, then starch storage, then structural growth with its growth respiration. Starch is deposited in proportion to the excess of sugar over an organ-specific target and mobilized in proportion to the deficit. There is no upper limit to starch and no feedback from carbohydrate status to photosynthesis. Maintenance respiration of wood and roots is proportional to structural carbon with a $Q_{10}$ of 2 at air temperature. Shoot emergence, floral development and fruit set are paid from trunk soluble sugar alone. The exchange conductances, reserve kinetics and respiration coefficients are uncalibrated assumptions.

\subsection{Water transport and soil}
Xylem water potential is solved for two nodes. The first carries the root system. The second lies at the leaf-area-weighted mean leaf height and carries the trunk, shoots, all leaves and all fruit. Root and axial conductances scale with leaf area. All leaves and fruit thus share one xylem water potential apart from a gravitational term, and the position of an organ acts on it through absorbed radiation and, for fruit, through view factors. One soil compartment represents a 0.30~m root zone. Rain and irrigation enter the soil balance, infiltration, storage and drainage determine the root-zone water content, and a retention table for volcanic-ash soil converts it to water potential \citep{jejuares2008}. Soil evaporation is not represented. The ground area assigned to the tree is that of a mature orchard spacing, so that root uptake hardly changes the soil water content.

\subsection{Flowering and fruit set}
Reproductive sites are assigned to nodes of the previous spring's shoots using published flowering densities of satsuma mandarin \citep{yahata}. The source reports densities for 22- to 24-year-old trees of another early cultivar. The density observed after early harvest (97.6 flowers per 100 nodes, the highest among the harvest dates of the source) was used unless stated otherwise, and the densities observed in two years after customary harvest (47.3 and 14.9) defined the crop-load scenario. The phenological thresholds follow cultivar observations \citep{phenology}, with the budburst threshold used as a proxy for the start of visible floral development. Relative timing of intermediate BBCH stages uses sweet-orange data \citep{schneider}, and the floral carbon budget uses grapefruit measurements \citep{bustan}. A bud opens after both its thermal requirement and carbon payment are met. Full bloom is the day on which at least half of the eligible cohort has opened, and fruit age is given in days after full bloom (DAFB). Petals are shed three days after opening. Ovaries first request fruit establishment 25 days after individual opening and unpaid ovaries can retry through DAFB~27, after which they abscise. The scenario reserves the trunk maintenance cost of the following hour before allocating soluble sugar to reproductive organs. Physiological fruit drop after the set deadline and fruit thinning are not represented, and the first calendar year is fruit-free. Fruit are removed on 25 November.

\begin{figure}[tbp]
\centering
\includegraphics[width=\linewidth,height=0.70\textheight,keepaspectratio]{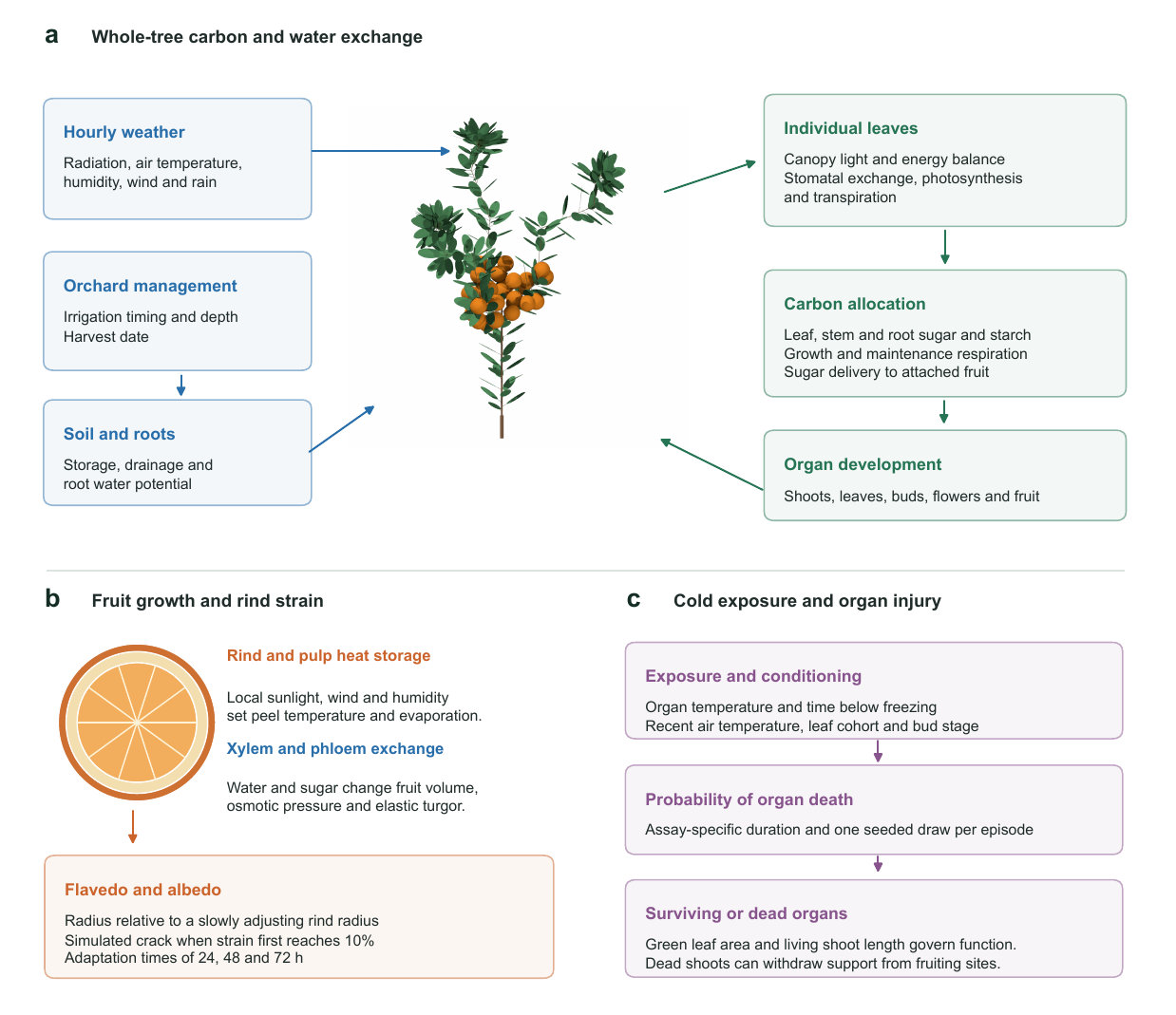}
\caption[Carbon and water exchange, fruit rind deformation and freeze injury in a functional--structural model of satsuma mandarin.]{\textbf{Carbon and water exchange, fruit rind deformation and freeze injury in a functional--structural model of satsuma mandarin.} \textbf{a,} Hourly weather and three-dimensional organ positions determine the light available to each leaf. Leaf exchange supplies carbon to organ sugar and starch pools. Rain, irrigation and root-zone storage determine water supply. Carbon allocation supports shoot and leaf development, flowering and fruit growth. Changes in organ position and size update the canopy used in subsequent light calculations.\protect\newline \textbf{b,} Each attached fruit exchanges sugar and water with the tree. A heat balance for 24 peel surface cells and a pulp compartment couples radiation, convection and evaporative cooling to water loss. Fruit water and dry mass determine volume. Turgor starts at the pressure calculated at fruit set and then changes with elastic storage and irreversible wall expansion \citep{ortega}. The effective bulk modulus is assumed to be 8 MPa. Flavedo and albedo strain use the same slowly adjusting reference radius. For each assumed adjustment time, the model records a simulated crack when strain first reaches 10\%.\protect\newline \textbf{c,} Freeze injury depends on tissue temperature, exposure duration and leaf cohort or bud stage \citep{yamada87}. In the acclimation scenario, the fraction of the preceding 500 hourly air temperatures at or below 10 \degC{} weights the November and January chamber responses \citep{ebel}. One repeatable susceptibility draw applies per organ per freezing episode. Each leaf's temperature drives gas exchange. Shoots and floral sites use hourly air temperature when organ measurements are unavailable. Recorded surviving green area and living shoot length can scale function. Loss of a supporting shoot can remove attached reproductive organs.}\label{fig:model}
\end{figure}

\subsection{Fruit carbon, water and heat balances}
Each attached fruit keeps its own dry mass $D$, water mass $W$ and turgor $P_f$ (\Fref{fig:model}b). For one fruit, the mass balances in grams per hour are
\begin{align}
\dot D &= U_s-R_m-R_g, &
R_g &= q_g\,\frac{\max(U_s-R_m,0)}{1+q_g},\label{eq:dry}\\
\dot W &= U_x+U_p-E. \label{eq:water}
\end{align}
Here $U_s$ is net sugar import, $R_m$ is maintenance respiration and $R_g$ is growth respiration. The coefficient $q_g$ applies to positive dry growth. Maintenance remains payable at the current temperature and dry mass. $U_x$ and $U_p$ are signed xylem and phloem influxes, and $E$ is outward surface water exchange. Phloem solution flux approximates water flux under the inherited dilute-solution convention \citep{fishman}. Vascular flows respond to the pressure and osmotic gradients between plant and fruit. Fruit osmotic pressure is computed from a soluble fraction of dry mass that is fixed at 0.45; sugar and acid metabolism are not simulated.

Sugar import includes a saturating active term, bulk transport and passive exchange. The active term is proportional to $D V_{\max} C_p/(K_M+C_p)$, where $K_M$ is the half-saturation constant. Its developmental multiplier is
\begin{equation}
f(a,T,s)=\exp\!\left[-1.69\times10^{-6}
  \left(24\,a\,s\,1.4^{(T-21)/10}\right)^2\right].
\label{eq:clock}
\end{equation}
Here $a$ is the time in days since fruit establishment plus 25 days, which equals DAFB for fruit established on DAFB~25 and is up to two days smaller for fruit established later, $T$ is the hourly mean pulp temperature in degrees Celsius and $s$ scales the transport clock. With $s=1$ the multiplier is the complement of the time course of the phloem reflection coefficient in a tomato fruit model \citep{devisser}; here it scales active uptake only. Only $V_{\max}$ and $s$ were fitted. The conductivities, the reflection coefficient, $K_M$, the wall extensibility and the yield pressure are the peach values of \citet{fishman}. The relation of surface area to fresh mass and the surface conductance to water vapor were taken from harvested tangor and sweet orange \citep{hikida2006,benyehoshua1985}. The respiration coefficients, the soluble fraction of dry mass and the background osmotic pressures were assumed, and they differ from the peach values (Supplementary Table~S3). The simulations do not resolve fruit cell division or sugar metabolism at the cellular level.

Fruit volume $V$ follows dry and water mass at fixed density. A fruit is established with 0.21~g dry mass and 0.84~g water. Initial turgor at set comes from the algebraic fruit pressure balance. Thereafter, elastic storage and irreversible expansion are coupled as
\begin{equation}
dP_f=\epsilon\left[d\log V-\phi\max(P_f-Y,0)\,dt\right],\label{eq:turgor}
\end{equation}
where $\epsilon=8$~MPa is an assumed effective bulk modulus, $\phi$ is wall extensibility and $Y$ is the yield pressure \citep{ortega}. Updated pressure feeds back on subsequent vascular fluxes. Tree-level accounting converts fruit dry-material fluxes to carbon units with a carbon fraction of 0.4.

Each fruit has 24 peel surface elements and one pulp compartment; peel denotes the rind surface, and rind the flavedo and albedo together. The energy balance uses direct and diffuse light, longwave exchange, convection \citep{whitaker1972}, conduction and latent heat loss. Surface water exchange responds to temperature and humidity and feeds into Eq.~\ref{eq:water}. Orange-derived shortwave reflectance and longwave emissivity are 0.63 and 0.98 \citep{orangeoptics}. Peel and pulp thermal conductivity and heat capacity were transferred from tabulated orange properties \citep{thermalorange}. Five Huangyan peel-to-whole-fruit fresh-mass ratios partition tissue thermal mass. The ratios were interpolated between sampling dates. Before the first sampling date and after the last, the nearest observed ratio was used. The rendered peel color follows an on-tree ‘Aoshima’ color series \citep{mitalo} and does not respond to the simulated fruit state.

\subsection{Rind strain}
At each hourly boundary a reference radius $r_0$ approaches the actual radius $r$ by the fraction $1-\exp(-1/\tau)$ for an adaptation time $\tau$ of 24, 48 or 72~h, starting from the radius at fruit establishment. Rind strain is $(r-r_0)/r_0$ and the model flags a simulated crack when it first reaches 0.10. Flavedo and albedo use the same radii. The adaptation times and the 10\% threshold are scenario assumptions. For a fruit whose radius grows exponentially at a relative rate $g$ per hour, the index converges to
\begin{equation}
\varepsilon_\infty=\left(1-e^{-g}\right)\frac{e^{-1/\tau}}{1-e^{-1/\tau}}\approx g\left(\tau-\tfrac{1}{2}\right),\label{eq:strain}
\end{equation}
so that the index measures relative radial growth rate scaled by the adaptation time (Supplementary Methods). The 10\% threshold corresponds to steady relative radial growth of 0.43, 0.21 and 0.14\%~h$^{-1}$ for $\tau$ of 24, 48 and 72~h.

\subsection{Freeze injury}
Each living leaf's solved temperature is used for the freeze assessment. Below $-5$~\degC{} the leaf temperature and gas-exchange responses were extrapolated to a lower limit of $-12$~\degC{}, with each such leaf-hour flagged. Shoot and floral-site exposures use hourly air temperature as a proxy in the absence of a supplied organ temperature, and the module records the temperature source per organ. Root mortality requires a depth-specific root temperature and a matching mortality profile, neither of which was available. For a winter leaf or shoot, four consecutive subzero hours trigger comparison of the warmest of those hours with chamber mortality tables for potted ‘Miyagawa Wase’ in November and January \citep{yamada87,yamada85}. Mortality is interpolated linearly between the tabulated temperatures and is defined beyond them only where the terminal tabulated value is 0 or 1. The fraction of the preceding 500 hourly air temperatures at or below 10~\degC{} at the onset of the freeze episode weights the November and January responses. This count is the cold-hardiness index of \citet{ebel}; its use as a weight between two mortality tables is an assumption of this model. Leaves formed during the current growing cycle use the table for new leaves; the nursery leaves have no assigned cohort and are not assessed. One reproducible susceptibility value is drawn per organ and freeze episode, and the organ dies when the value is below the largest mortality reached in the episode. The probability of death in an episode therefore equals that maximum, and expected mortality was computed from the simulated leaf temperatures without resampling. A leaf killed at the end of an hour ceases assimilation and respiration in the next interval and remains in the canopy geometry. A dead shoot ceases metabolism and its attached leaves and reproductive sites lose support. An identified floral site uses the flushing-bud assay only at a matched developmental stage \citep{nakagawa}. The module does not represent ice nucleation, supercooling or the kinetics of acclimation and deacclimation.

\subsection{Numerical solution and software}
Weather forcing is hourly and constant within the hour. Plant state is advanced by explicit steps of at most 300~s. A step that violates a constraint is halved down to 0.01~s, beyond which the simulation stops with a recorded cause. The constraints include a unique solution for $C_p$, sufficient soluble sugar in each organ to pay its respiration and export, non-negative pools and fruit turgor, and closure of the carbon and water ledgers within $10^{-8}$ and $10^{-7}$~g per step. There is no rule for the death or abscission of a starved organ. Light is traced for every hour with the geometry of that day; flushing, flowering events, leaf abscission and geometry are updated at midnight. Simulations used Julia~1.12.7 with pinned package versions and a graphics-processor ray tracer; the software versions, checkpoints and input checksums are recorded with each run. Two kinds of numerical stop occurred before the requested end of runs; they are identified in \Tref{tab:runs} and explained in Supplementary Methods.

\subsection{Field calibration and Namwon simulations}
Paired whole-fruit fresh and dry masses were digitized from Fig.~1 of \citet{chen}, who sampled ‘Miyagawa Wase’ on 22-year-old trees in Huangyan, Zhejiang, in 2000. Water mass was derived as fresh minus dry mass. The five dates were 30 July, 1 and 22 September, 14 October and 4 November. The published graph did not define its error-bar statistic. Reading bounds from the graph were retained as digitization uncertainty. Regional reanalysis and satellite-based series provided weather at an orchard-location proxy \citep{era,power,gelaro2017}. The simulation stored hourly forcing on UTC+09:00. Each observation date was matched to the saved midnight state equivalent to 23:00 China standard time on that date. Sampling dates were used directly because the orchard bloom date was unavailable. The simulated tree was a nursery tree planted on 1 January 1999 that carried 26 fruit in its second year, with root-zone water potential fixed at $-0.03$~MPa. The objective was the root mean square difference between observed whole-fruit dry mass and simulated mean attached-fruit dry mass on those dates, with equal weight per date. Fourteen coefficient pairs were evaluated in a finite search. The search used the algebraic turgor closure of \citet{fishman}; the selected pair was then run with the elastic formulation, which changed the dry-mass error in the fourth decimal place. Water and fresh mass were assessed on the same material and were not fitted. In the Huangyan runs the leaf energy balance was solved on one day and leaf exchange otherwise used air temperature.

Namwon weather was aligned to Korea standard time (KST) at 33.277$^\circ$N, 126.704$^\circ$E. Gridded reanalysis and satellite products supplied the weather outside the canopy \citep{power}; no station record was used. The grid cell behaves as a sea surface. Between January 2015 and February 2017 its surface temperature did not fall below 7.8~\degC{}, air temperature fell below 0~\degC{} in 24 hours only, with a minimum of $-2.2$~\degC{}, and the median wind speed at 2~m was 4.8~m~s$^{-1}$ (Supplementary Methods). A documented ‘Miyagawa Wase’ orchard on Haengwon-series soil motivates the Namwon site choice \citep{kang}. The simulations used a volcanic-ash soil parameterization whose hydraulic constants are scenario values.

\Tref{tab:runs} lists the simulations behind each figure. The March 2015 planting supplies all canopy stages, daily growth and June organ-temperature maps in \Fref{fig:canopy}. A separate January 2015 planting supplies the June leaf-gas-exchange and annual carbon-accounting examples. The archived seasonal fruit-exchange example solved fruit temperatures throughout and individual leaf temperatures on a selected winter day. Winter and irrigation comparisons start from paired copies of an accepted Namwon tree within each experiment. Counts of organs describe one simulated individual.

\begin{table}[tbp]
\caption{\textbf{Simulations used in this study.} All Namwon runs used the fitted fruit transport pair, the elastic fruit-water formulation and the volcanic-ash root zone. Flowering density: highest, 97.6 flowers per 100 nodes. Leaf energy balance: hours in which each leaf solved Eq.~\ref{eq:leaf}; otherwise leaf exchange used air temperature. Stops are numerical stops before the requested end (see text).}\label{tab:runs}
\footnotesize
\setlength{\tabcolsep}{3pt}
\begin{tabularx}{\linewidth}{@{}>{\raggedright\arraybackslash}p{22mm}>{\raggedright\arraybackslash}p{38mm}>{\raggedright\arraybackslash}p{20mm}>{\raggedright\arraybackslash}p{20mm}L@{}}
\toprule
Use & Tree and period & Flowering density & Leaf energy balance & End of accepted integration\\
\midrule
\Fref{fig:calibration}b & Huangyan, planted 1 Jan 1999; 14 coefficient pairs; algebraic turgor & Highest & 1 Sep 2000 only & 7 pairs, including the selected pair, stopped after the last sampling date (4 Nov 2000); 4 were run to that date only; 3 reached 3 Dec 2000 (requested)\\
\Fref{fig:calibration}a,c,d & Huangyan, same tree; selected pair & Highest & 1 Sep 2000 only & 5 Nov 2000 (requested)\\
\Fref{fig:canopy} & Namwon, planted 1 Mar 2015; requested to 1 Mar 2020 & Highest & All hours & 14 Nov 2016, 04:00; soluble sugar of a young shoot exhausted\\
\Fref{fig:leaf}; boundary trees for Figs.~\ref{fig:winter} and \ref{fig:rind} & Namwon, planted 1 Jan 2015 & Highest & All hours & States saved on 25 Dec 2015, 14 Feb and 12 May 2016\\
\Fref{fig:allocation} & Namwon, planted 1 Jan 2015 & Highest & All hours & 1 Aug 2016, 13:00; no admissible phloem concentration, traced to the tolerance of the leaf energy balance\\
\Fref{fig:fruit} & Namwon, planted 1 Jan 2015 & Highest & 24 Jan 2016 only & 13 Nov 2016, 06:00; soluble sugar of a young shoot exhausted\\
Crop load (\Tref{tab:cropload}) & Namwon, planted 1 Jan 2015; requested to 1 Dec 2016; second computer & Three densities & 24 Jan 2016 only & Highest: 13 Nov 2016, 06:00, as in \Fref{fig:fruit}; others: 1 Dec 2016 (requested)\\
Crop load, all-hours check & Namwon, planted 1 Mar 2015; second computer & 47.3 per 100 nodes & All hours & 1 Aug 2016, 13:00; same cause\\
Winter forcing check & Boundary trees of 25 Dec 2015 and 14 Feb 2016; 72 h; second computer & Highest & All hours & Completed\\
\bottomrule
\end{tabularx}
\end{table}

\subsection{Winter exposure and irrigation experiments}
Air-temperature offsets of 0, $-1$, $-3$, $-5$ and $-10$~\degC{} were applied for 72 hours on 25--27 December 2015 and 14--16 February 2016. In a separate challenge, air temperature was 0~\degC{} during hours with incoming shortwave radiation and $-10$~\degC{} in darkness. Each treatment began with a copy of the same January-planted tree for its seasonal window. The archived tree supplied the living organ inventory and the preceding weather supplied the 500~h thermal history at the start of the winter experiment. Radiation, wind and relative humidity followed the Namwon record. Because the longwave irradiance of the record was retained while the air was cooled, the radiative environment of these treatments is warmer than the imposed air. The treatments were therefore repeated with the downward and upward longwave irradiances multiplied by the fourth power of the ratio of imposed to recorded absolute air temperature, which keeps the recorded effective emissivities.

This exploratory irrigation experiment used one January-planted tree, a 0.30~m volcanic-ash root zone and hourly Namwon weather under a rain shelter. Soil water was assigned as a treatment boundary. Both copies retained the same organs, carbon and fruit water accounts, rind reference radii and irreversible event history. The tree was conditioned at volumetric soil water content 0.330 on 9 May 2016. At 00:00 KST on 12 May the same bearing tree was exposed to a prescribed soil water content of 0.250. Four hours later the two runs received 22 or 72~mm of irrigation over eight hours (2.75 or 9~mm h$^{-1}$). Follow-up ended at 00:00 KST on 15 May. All fruit present in both treatment runs immediately before irrigation were followed to the common endpoint. In each treatment, only the first threshold crossing for each fruit was counted.

\subsection{Crop load, reproducibility, independent observations and sensitivity}
Flower number is the only setting of the model that changes crop load. The January 2015 planting was therefore run to 1 December 2016 with each of the three flowering densities, in the configuration of \Fref{fig:fruit}. These runs were made on a second computer with the same pinned software, so that the run with the highest density repeats a published run. The March 2015 planting of \Fref{fig:canopy} was also repeated on the second computer with 47.3 flowers per 100 nodes and leaf energy balance in all hours; the flowering density has no effect before floral development starts, so that the first 383 days test reproducibility.

Published observations of satsuma mandarin that were not used for fitting or as parameters were compared with the corresponding model outputs (\Tref{tab:independent}; sources, locators and material in Supplementary Table~S8). They comprise fruit water and carbon budgets, tree and fruit water status, fruit size at different crop loads, leaf dry mass, fruit surface temperature, fruit drop and cracking. The comparisons are checks of plausibility; the observed trees differ from the simulated tree in age, site and year, and one source does not name its cultivar.

The leaf and fruit modules were examined separately with the boundary conditions that the tree had supplied in archived runs. For leaves, 207,192 leaf-hours of the January-planted tree (every seventh day from 1 August 2015 to 31 July 2016) were solved again with the absorbed radiation, water potential and area of each leaf held at their saved values. For fruit, one fruit of the run of \Fref{fig:fruit} was integrated from its establishment to 13 November 2016 with the fruit equations of the package, while phloem sugar concentration, xylem water potential, pulp temperature and surface water loss per unit of fruit surface were held at their saved hourly values. Each parameter or forcing term was changed by $\pm$10\%, one at a time; other steps are stated with the results. The unchanged replays recovered every stored leaf temperature and the stored fresh and dry mass of the fruit within 0.12\%. Because the tree boundary is fixed, the responses are those of the modules alone. The response of the coupled tree to $V_{\max}$ was taken from two calibration runs that differed only in that coefficient.

\section{Results}
\subsection{Dry-mass calibration left a late-season water excess}
\begin{figure}[tbp]
\centering
\includegraphics[width=\linewidth,height=0.70\textheight,keepaspectratio]{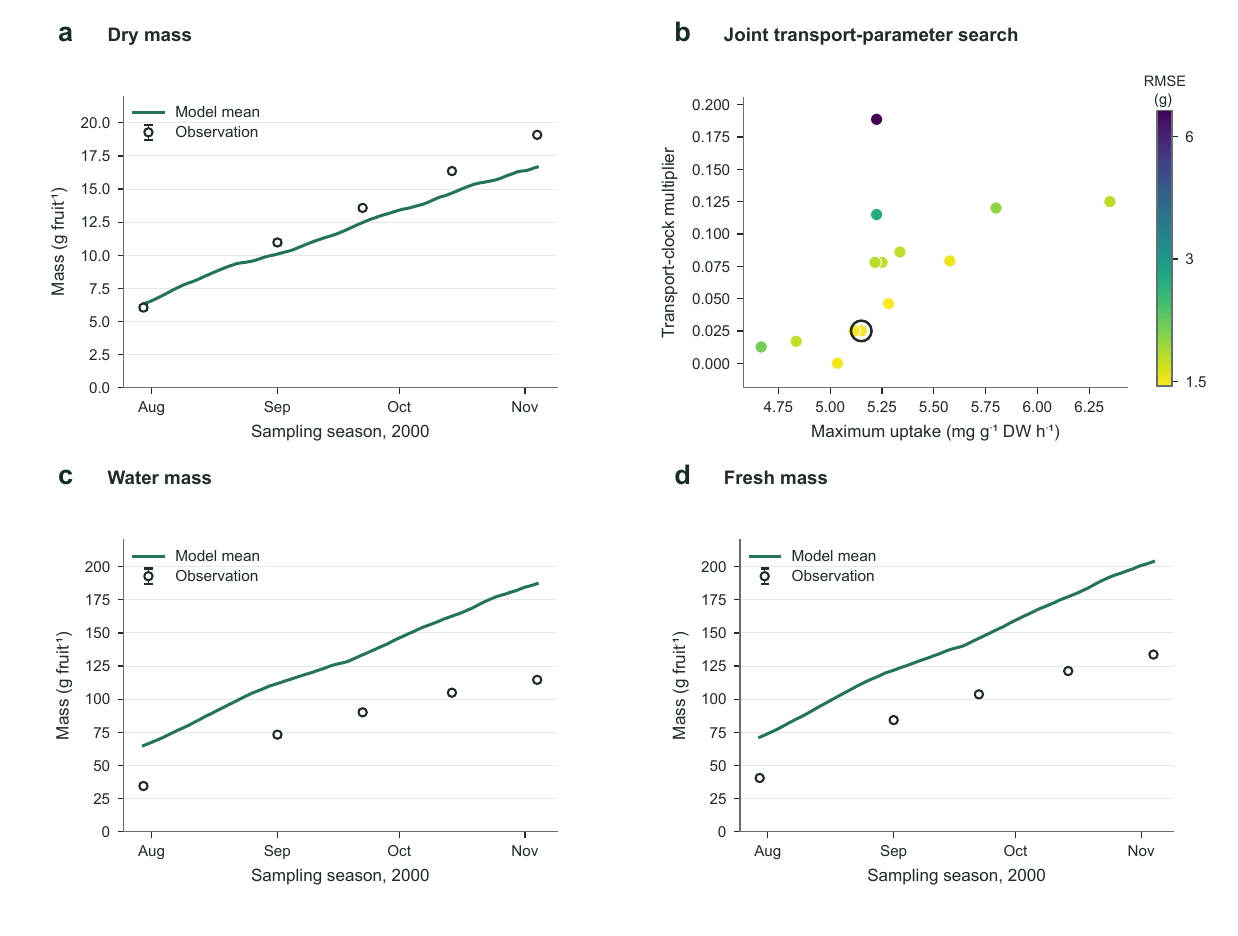}
\caption[Joint calibration of fruit sugar-transport capacity and its developmental timing in Huangyan, Zhejiang.]{\textbf{Joint calibration of fruit sugar-transport capacity and its developmental timing in Huangyan, Zhejiang.} \textbf{a,} Open circles labeled Observation are the whole-fruit dry masses digitized from the filled diamonds in panel A of Fig.~1 on p.~160 of \citet{chen}. The samples were collected from ‘Miyagawa Wase’ in Huangyan in 2000. The line is the daily mean of 26 attached model fruit driven by regional weather. Dates refer to China standard time. Each observed date received equal weight in calibration. \textbf{b,} Each point is one jointly tested pair of maximum active sugar-uptake rate and transport-clock multiplier, evaluated on all five dates. Color gives root mean square error (RMSE). The black open circle marks the selected pair, a maximum uptake of 5.15 mg substrate g$^{-1}$ dry mass h$^{-1}$ and a transport-clock multiplier of 0.025. The fit gave an RMSE of 1.462 g per fruit. The finite search did not establish a unique parameter pair.\protect\newline \textbf{c,d,} Fruit water mass (c) and fresh mass (d) use the same ordinate and were excluded from the fitting objective. The fresh-mass markers in d were digitized from panel B of the same published figure. For each date the observation shown in c is derived water mass, computed as the digitized whole-fruit fresh mass minus the corresponding dry mass. Whiskers give the digitization reading bounds. The original figure does not specify marker aggregation or the error-bar statistic. On 4 November the model gave 187.20 g water per fruit against 114.58 g derived from field measurements. The weather series uses reanalysis and satellite products for a regional orchard-location proxy. The original plot coordinates and bloom date were unreported.}\label{fig:calibration}
\end{figure}

The selected $V_{\max}$ was 5.15~mg substrate g$^{-1}$ dry mass h$^{-1}$ and $s$ was 0.025 (\Fref{fig:calibration}). Dry-mass RMSE was 1.462~g per fruit across the five sample dates. Mean simulated dry mass rose from 6.34 to 16.66~g over the sampling interval, compared with digitized values of 6.05 and 19.09~g. By 4 November, simulated water mass reached 187.20~g per fruit compared with 114.58~g inferred from the field samples, a difference of 72.62~g. The model therefore understated final dry mass while overstating the water component of fresh mass. Across the five dates the error in water mass was 50.8~g (RMSE), and simulated dry-matter content was 8.2--8.9\% against 13.0--14.9\% observed (Supplementary Fig.~S2). The sugar concentration implied by the fixed soluble fraction was correspondingly 53--62\% of the value implied by the observed masses. Seven of the 14 tested pairs, including the selected pair, reached a numerical limit after the last sampling date, four were integrated to that date only, and three, all with clock scales of 0.115 or more, completed the season to 3 December. The finite profile did not identify a unique combination of transport capacity and developmental timing. With $s=0$ and a $V_{\max}$ of 5.04~mg~g$^{-1}$~h$^{-1}$ the error was 1.496~g, and at the selected $s$ the multiplier of Eq.~\ref{eq:clock} remained above 0.97 throughout fruit development, so that the developmental decline of active uptake was effectively switched off and one coefficient, $V_{\max}$, carried the fit.

The shortfall of dry mass on the last date did not depend on the fitted coefficients. Twelve of the 14 pairs, with $V_{\max}$ between 4.67 and 6.35~mg~g$^{-1}$~h$^{-1}$, ended on 4 November between 16.1 and 16.7~g, against 19.09~g observed. Between two runs that differed only in $V_{\max}$, the relative change of fruit dry mass per relative change of $V_{\max}$ fell from 1.7 on 30 July to 0.5 on 14 October and $-0.2$ on 4 November. The calibration tree carried 26 fruit on 315--324 leaves. Its phloem sugar concentration fell from 0.16~g~g$^{-1}$ in May to 0.03 in August and 0.009 in November, its respiration exceeded gross assimilation from August, and its starch fell from 219~g~C in mid June to 18~g~C on 4 November while the fruit accumulated 172~g~C (Supplementary Table~S7, Supplementary Fig.~S1). Late fruit growth was thus limited by the carbon supply of the simulated tree, and the fit determined $V_{\max}$ mainly through the early dates.

\subsection{The canopy linked organ position to diurnal gas exchange}
\begin{figure}[tbp]
\centering
\includegraphics[width=\linewidth,height=0.70\textheight,keepaspectratio]{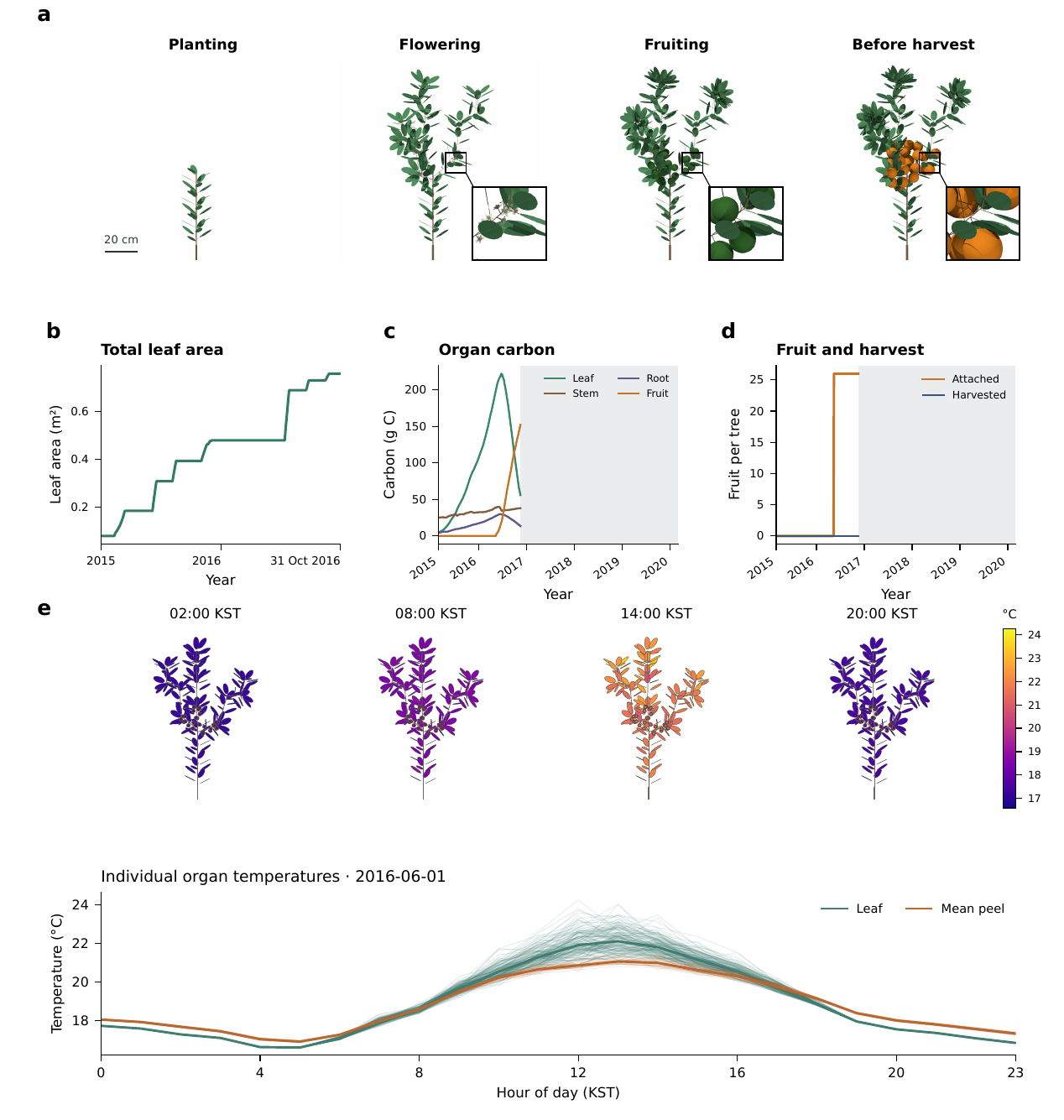}
\caption[Growth and individual organ temperatures of a March-planted satsuma mandarin tree in Namwon.]{\textbf{Growth and individual organ temperatures of a March-planted satsuma mandarin tree in Namwon.} \textbf{a,} Four views of one unpruned tree simulated with CitrusFSPM 0.1.0. Scenes show planting (1 March 2015), flowering (16 April 2016), fruiting (25 July 2016) and the last saved fruit-bearing canopy (14 November 2016). The saved organ positions, leaf areas, flower stages and fruit radii were rendered as VirtualPlantLab meshes with the same orthographic camera, lighting and spatial scale. Scale bar, 20 cm. Black boxes mark the regions enlarged in the flowering, fruiting and preharvest views. The last view precedes the scheduled harvest on 25 November 2016 by 11 days.\protect\newline \textbf{b,} Daily total leaf area from planting on 1 March 2015 through 31 October 2016, inclusive (611 daily states). \textbf{c,d,} Carbon in leaves, stems, roots and attached fruit (c), and attached and cumulatively harvested fruit (d) for the same tree. Organ carbon includes structural carbon, soluble sugar and starch. In c and d the curves end at the last accepted midnight on 14 November 2016. Gray shading spans the remainder of the requested five-year interval.\protect\newline \textbf{e,} Four hourly maps and 24-hour trajectories on 1 June 2016 for all 151 leaves and 26 attached fruit. Leaf blades and fruit circles share an absolute temperature scale in the maps. Thin lines follow individual organs and thick lines give separate hourly medians for leaves and fruit. Leaf temperature is the accepted end-of-interval energy-balance value. The peel temperature is an area-weighted surface mean averaged over the labeled hour (KST).}\label{fig:canopy}
\end{figure}

The March-planted tree carried 32 open flowers on 16 April 2016 and 26 attached fruit on 25 July 2016 (\Fref{fig:canopy}a), a fruit set of 81\% at about six leaves per fruit, and eight to nine leaves per fruit after the June flush. The integration reached 14 November 2016 at 04:00 KST (14,980 of 43,848 requested hours). It stopped because the soluble sugar in a young shoot could no longer cover its respiration and export at the minimum time step, while the vegetative organs of the tree together held 20.1~g~C of sugar and starch. On 31 October 2016, total leaf area was 0.760~m$^2$ (\Fref{fig:canopy}b). Tree carbon stock at the final recorded midnight on 14 November was 259.54~g~C (\Fref{fig:canopy}c). The tree still carried 26 fruit, 11 days before its scheduled harvest, and none had been harvested (\Fref{fig:canopy}d). The leaf carbon in \Fref{fig:canopy}c is mostly starch. Leaf structural carbon was constant at 55~g~C per m$^2$ of leaf, whereas total leaf carbon peaked at 454~g~C~m$^{-2}$ on 11 June 2016, when non-structural carbon was 88\% of leaf carbon and 77\% of the carbon of all vegetative organs. By 14 November these reserves had been drawn down to 25\% and 19\%, while fruit carbon had risen to 152~g~C. On 1 June 2016, the same tree carried 151 leaves and 26 fruit. At 13:00--14:00 KST the temperatures of individual leaves spanned 20.92--24.04~\degC{} and the hourly mean peel temperatures spanned 20.81--21.47~\degC{} (\Fref{fig:canopy}e).

\begin{figure}[tbp]
\centering
\includegraphics[width=\linewidth,height=0.70\textheight,keepaspectratio]{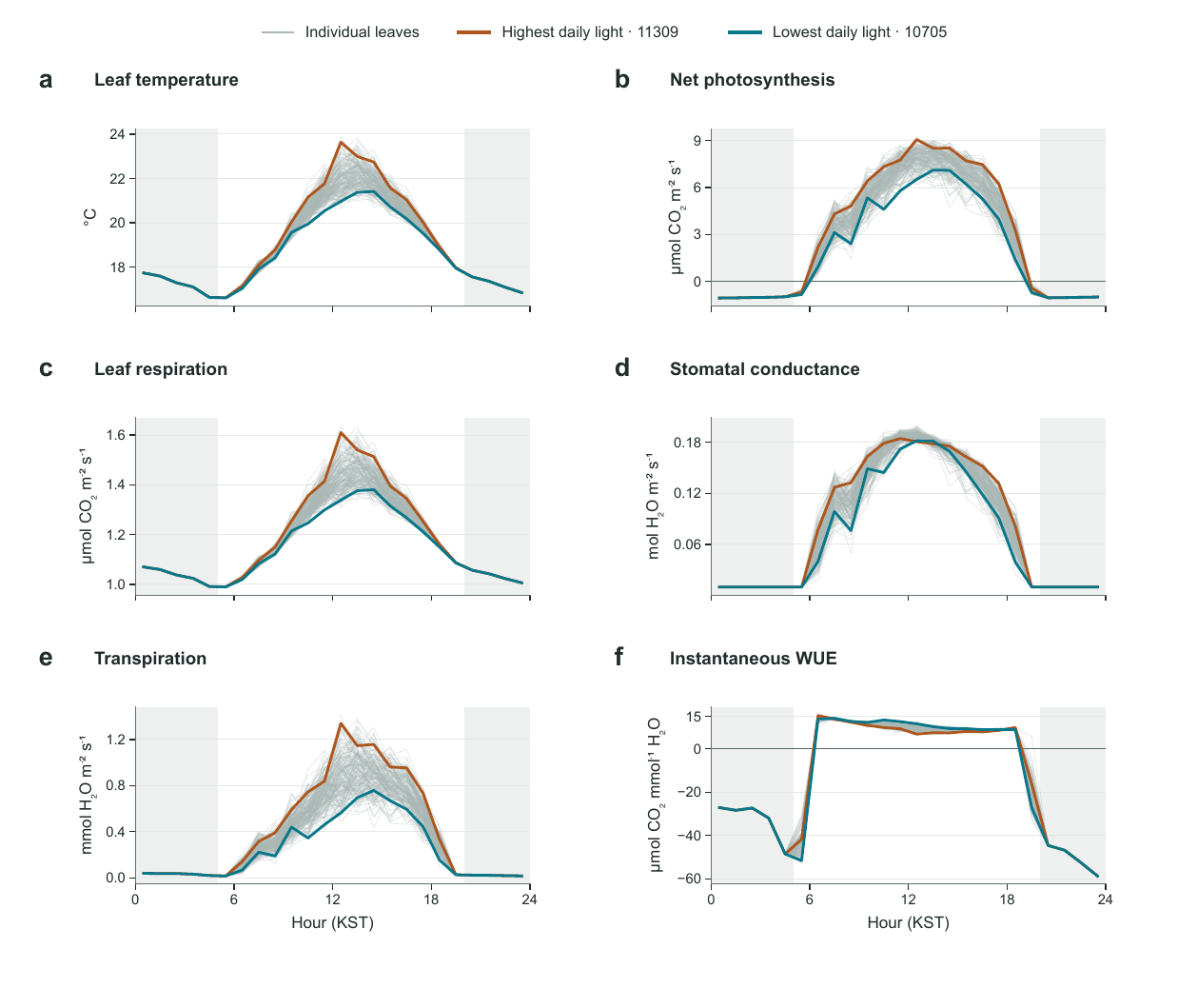}
\caption[Diurnal gas exchange of individual leaves on a fruit-bearing tree in Namwon.]{\textbf{Diurnal gas exchange of individual leaves on a fruit-bearing tree in Namwon.} \textbf{a--f,} Leaf temperature (a), net CO$_2$ assimilation (b), leaf respiration (c), stomatal conductance to water vapor (d), transpiration (e) and instantaneous water-use efficiency (WUE, f) for all 163 leaves of the January-planted reference tree on 1 June 2016. Gray lines follow individual leaves for 24 h. The highlighted leaves received the highest (ID 11309, 30.26 mol photons m$^{-2}$ d$^{-1}$) and lowest (ID 10705, 14.32 mol photons m$^{-2}$ d$^{-1}$) daily absorbed photosynthetically active photon flux. Each line retains the same leaf ID throughout. Gray backgrounds mark hours in which every leaf received zero absorbed photosynthetically active radiation.\protect\newline Points in the trajectories are hourly gas-exchange evaluations, placed at interval midpoints (KST). The native leaf solver was evaluated at each saved leaf temperature, absorbed photon flux, vapor-pressure deficit, water potential and photosynthetic capacity. Recovered net assimilation agrees with the stored value at all 3,912 leaf-hours. Respiration is the biochemical CO$_2$ release term used in the leaf gas-exchange equation. Instantaneous WUE is net assimilation divided by transpiration, in $\mu$mol CO$_2$ per mmol H$_2$O. It is negative when net CO$_2$ release coincides with water loss and is undefined at zero transpiration.}\label{fig:leaf}
\end{figure}

On 1 June 2016 the January-planted reference tree carried 163 leaves and 27 fruit at 46 DAFB. At 13:00--14:00 KST, individual leaf temperatures ranged from 21.01 to 23.83~\degC{}, and hourly mean peel temperatures from 20.81 to 21.47~\degC{} (\Fref{fig:leaf}a). The leaves receiving the highest and lowest daily absorbed photon flux received 30.26 and 14.32~mol photons m$^{-2}$ d$^{-1}$, respectively (\Fref{fig:leaf}). Their corresponding net assimilation rates at 13:00 were 8.51 and 7.12~$\mu$mol CO$_2$ m$^{-2}$ s$^{-1}$. Transpiration was 1.15 and 0.70~mmol H$_2$O m$^{-2}$ s$^{-1}$, giving instantaneous water-use efficiencies of 7.43 and 10.23~$\mu$mol CO$_2$ per mmol H$_2$O. Higher net assimilation in the more exposed leaf coincided with a proportionately larger water loss. Re-evaluation of gas exchange at the saved states reproduced stored net assimilation for all 3,912 leaf-hours.

\subsection{The winter treatments separated thermal history from lethal injury}
\begin{figure}[tbp]
\centering
\includegraphics[width=\linewidth,height=0.70\textheight,keepaspectratio]{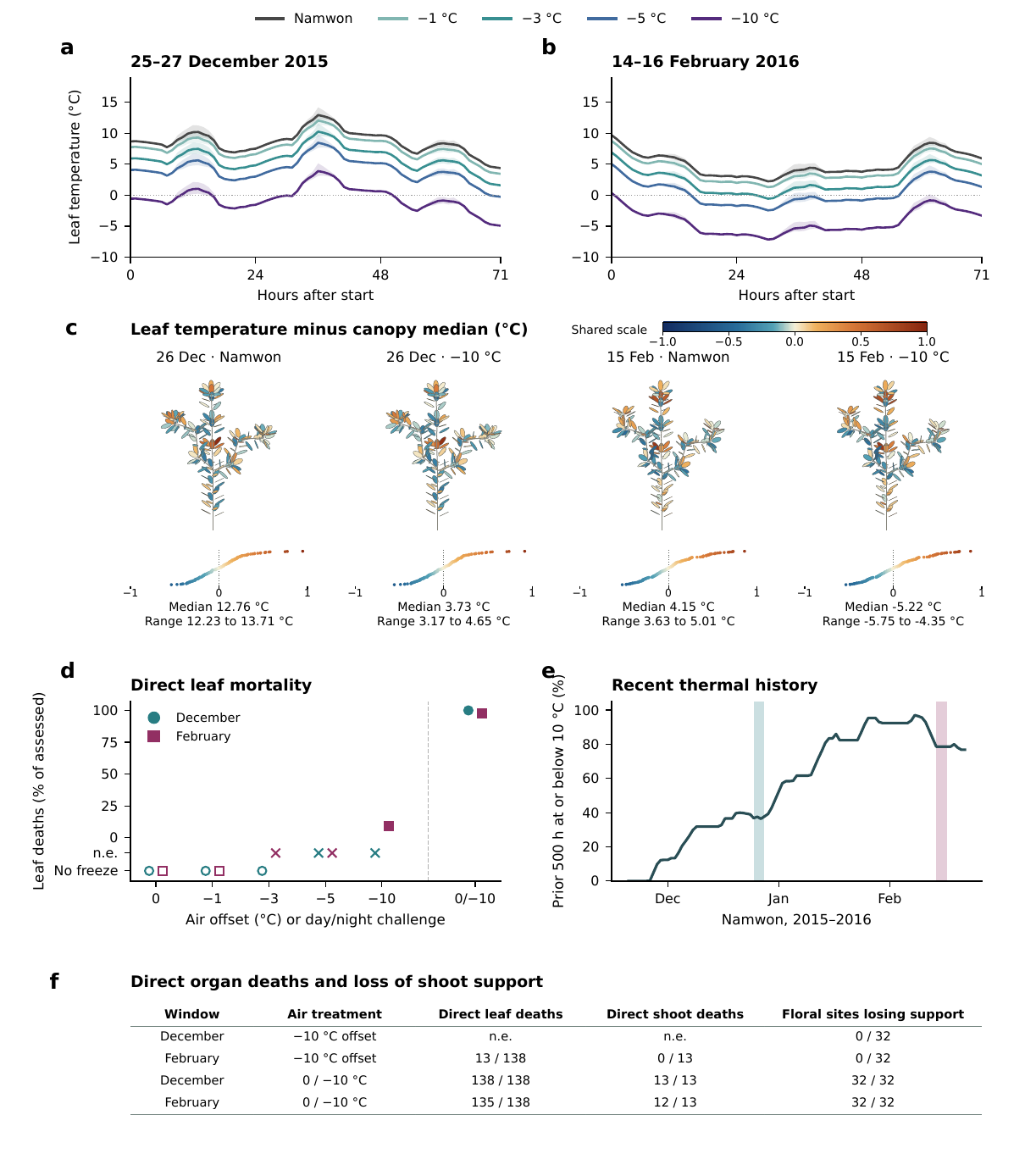}
\caption[Canopy temperature, cold history and organ freeze injury under Namwon air-temperature treatments.]{\textbf{Canopy temperature, cold history and organ freeze injury under Namwon air-temperature treatments.} \textbf{a,b,} The median and full range of hourly leaf temperatures for 163 leaves during 25--27 December 2015 (a) and 14--16 February 2016 (b). The five trajectories use the Namwon air record or a 1, 3, 5 or 10~\degC{} reduction, at the recorded radiation, humidity and wind. \textbf{c,} At 13:00 KST on the second day, each leaf is colored by its temperature minus the median of the 163 recorded leaves in that canopy. The four maps share a $-1$ to $+1$~\degC{} scale, shown by the horizontal color key above the four trees. Dots below each tree show all leaves ranked from coolest to warmest against the same horizontal deviation scale. The labels give the absolute median and minimum to maximum. The February $-10$~\degC{} map includes 13 leaves already functionally inactive at the start of the hour. \textbf{d,} Filled symbols give direct deaths among leaves with an assessable probability. Open symbols in the No freeze row identify treatments in which every leaf stayed above freezing. Crosses at n.e. (no estimate) indicate subzero exposure for which the chamber data supplied no mortality estimate. The separate 0/$-10$ treatment sets daytime and nighttime air temperatures to those absolute values. The draws were repeatable and the trees are simulated individuals. \textbf{e,} Percentage of the preceding 500 Namwon air-temperature hours at or below 10~\degC{} for the unmodified record. Shading locates the two 72-hour treatments. The index represents thermal history during seasonal hardening and reversal. \textbf{f,} Direct organ deaths are divided by the number with an assay estimate. The floral column counts sites that lost shoot support among 32 registered nodes. Floral stages remained unknown and the model assigned no direct bud mortality estimate. Equations evaluated below $-5$~\degC{} are flagged as extrapolations, including 1,848 illuminated leaf-hours under the February $-10$~\degC{} offset. All panels use the recorded longwave irradiance.}\label{fig:winter}
\end{figure}

At the beginning of the December and February trials, respectively, 36.8\% and 78.6\% of the previous 500 hours had been at or below 10~\degC{}. The February fraction had fallen from 93.8\% a week earlier (\Fref{fig:winter}e). The five air-temperature offsets produced different tissue exposures across the two windows. At a $-10$~\degC{} offset, the minimum leaf temperature reached $-4.93$~\degC{} in December and $-7.16$~\degC{} in February. The December exposure fell outside the chamber mortality curves, whose warmest tabulated temperature is $-6$~\degC{} and already carries mortality above zero in November; the absence of an estimate does not indicate the absence of injury. In February, 13 of 138 assessable leaves were killed (9.4\%). The remaining 25 leaves lacked a matched age cohort. The count of 13 is one realization of the susceptibility draw. The per-leaf probability of death ranged only from 0.100 to 0.113, giving an expected mortality of 14.0 leaves with a 95\% interval of 8 to 21. The identity of the killed leaves was thus decided by the draw and not by canopy position, because simulated night-time leaf temperatures were almost uniform.

In the February $-10$~\degC{} treatment thirteen shoots received an injury assessment and all survived; in December no shoot exposure fell within the tabulated range. Temperatures were recorded for 32 prospective flower sites, but their flushing stages were unknown. A direct floral-bud mortality percentage could not be assigned. The separate 0/$-10$~\degC{} day/night challenge killed all 138 assessable leaves and 13 of 13 assessed shoots in December, and 135 leaves and 12 of 13 shoots in February; the expected leaf mortalities were 137.5 and 133.3. In both windows all 32 prospective floral sites lost their supporting shoots (\Fref{fig:winter}f). At 13:00 KST on 15 February, the mean net assimilation of the 163 standing leaves declined from 4.72 to 2.19~$\mu$mol CO$_2$ m$^{-2}$ s$^{-1}$ between control and $-10$~\degC{} air. Mean leaf respiratory release declined from 0.42 to 0.20 in the same units. Across the same three days, whole-tree gross assimilation declined from 3.12 to 1.83~g~C (41.5\%). These rates incorporate each leaf's solved temperature and any preceding loss of function.

In the treatments above the leaves were warmer than the cooled air at night, by 0.6~\degC{} on average in both $-10$~\degC{} treatments, because the longwave irradiance of the record was retained. With the longwave irradiance scaled to the imposed air temperature the night-time difference between leaf and air was 0.0~\degC{} in February and $-0.2$~\degC{} in December (Supplementary Table~S6). The coldest leaf of the February $-10$~\degC{} treatment then reached $-7.76$~\degC{}, the probability of death rose to 0.151--0.165 per leaf, expected mortality to 21.1 leaves (95\% interval 13 to 30) and the realized count to 23; all 13 shoots again survived, and three-day gross assimilation was 1.67~g~C. In December the coldest leaf reached $-5.64$~\degC{}, still warmer than the tabulated range. The day/night challenge killed all 138 assessable leaves in both windows, with 13 of 13 shoots in December and 12 of 13 in February. The $-1$, $-3$ and $-5$~\degC{} treatments stayed outside the tabulated range with either forcing. Leaves stayed close to air temperature because the forcing combines strong wind with a warm surface below the tree. With air at $-3$~\degC{} under a sky that returns 70\% of black-body radiation, the energy balance of the model gives 2.0~\degC{} below air temperature at a wind speed of 0.5~m~s$^{-1}$ and 0.6~\degC{} below air temperature at 10~m~s$^{-1}$ (Supplementary Fig.~S4).

\subsection{Carbon allocation shifted toward fruit during the accounting year}
\begin{figure}[tbp]
\centering
\includegraphics[width=\linewidth,height=0.70\textheight,keepaspectratio]{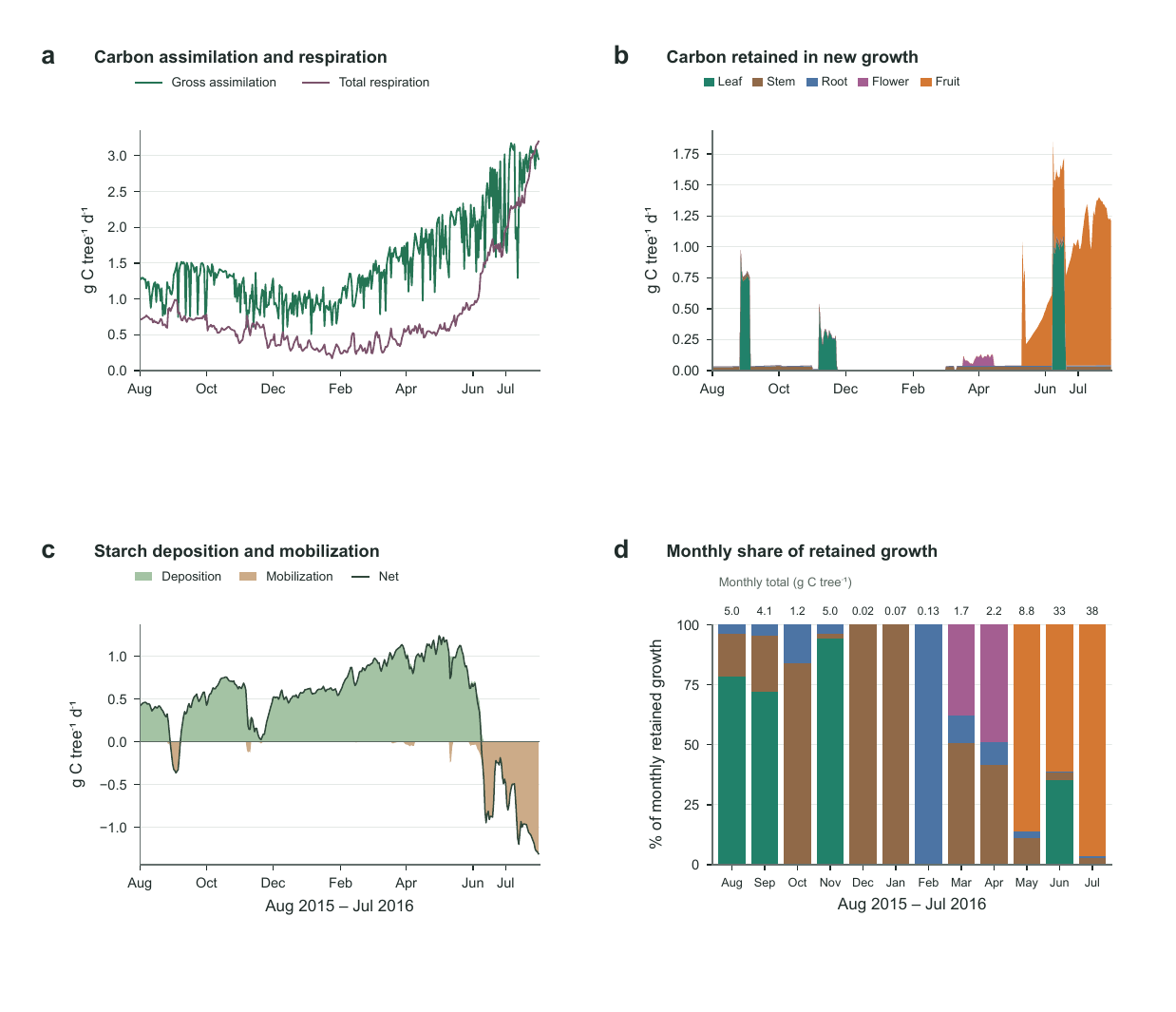}
\caption[Daily carbon allocation over an annual cycle in Namwon.]{\textbf{Daily carbon allocation over an annual cycle in Namwon.} \textbf{a,} Daily gross carbon assimilation and whole-tree respiration for the same January-planted, unpruned tree as in \Fref{fig:leaf} over the 366 days from 1 August 2015 to 31 July 2016 (KST). Total respiration includes growth and maintenance costs and the respiratory cost of organ formation. \textbf{b,} Carbon retained each day in new leaves, stems, roots, flowers and fruit. Vegetative sinks include structural growth and the structural fraction of new shoots at emergence. Flower growth is the retained portion of that day’s bud payment. Fruit growth includes net dry-carbon gain and additional carbon supplied at fruit set. Carbon already retained in the ovary is counted when the flower grows. Its transfer to the fruit is recorded separately in the source table.\protect\newline \textbf{c,} Daily starch deposition (positive) and mobilization (negative), summed across leaves, stems and roots. The line is their net exchange. \textbf{d,} Monthly allocation to each organ as a percentage of the carbon retained in new growth during that month. Numbers above the bars give the absolute monthly total in g C per tree. The denominator excludes starch turnover and respiration. Of 99.53 g C retained in new growth during the year, 64.65 g C accrued to fruit. The fruit share reached 96.6\% in July. The period covers bloom, fruit set and fruit growth through 106 days after full bloom. The original integration stopped at 13:00 KST on 1 August when the transport balance returned no admissible solution. A restart from midnight stopped at 12:00 when a leaf energy residual exceeded numerical tolerance.}\label{fig:allocation}
\end{figure}

From 1 August 2015 through 31 July 2016, 99.53~g~C was retained in new growth. Fruit accounted for 64.65~g~C, leaves for 23.26, stems for 7.88, roots for 1.99 and flowers for 1.74~g~C (\Fref{fig:allocation}). By July, fruit received 96.6\% of the carbon retained in that month's new growth. This denominator excludes respiration and starch turnover, and starch was the largest carbon sink of the year. Gross assimilation was 541.6~g~C and respiration 284.0~g~C (52\%). Of the net gain of 256.0~g~C in tree carbon stock, new growth took 39\% and starch 63\%, with a small decline in soluble sugar; starch rose from 32.4 to 194.1~g~C. Ovary carbon already charged to the tree was counted when paid and was distinguished from additional carbon committed at fruit set. The maximum absolute daily error in whole-tree carbon stock accounting was $2.0\times10^{-10}$~g~C over the 366 days. The accounting year ended at 106 DAFB. A further integration on 1 August encountered a numerical limit.

\subsection{Radiation exposure distinguished peel temperature more than final mass}
\begin{figure}[tbp]
\centering
\includegraphics[width=\linewidth,height=0.70\textheight,keepaspectratio]{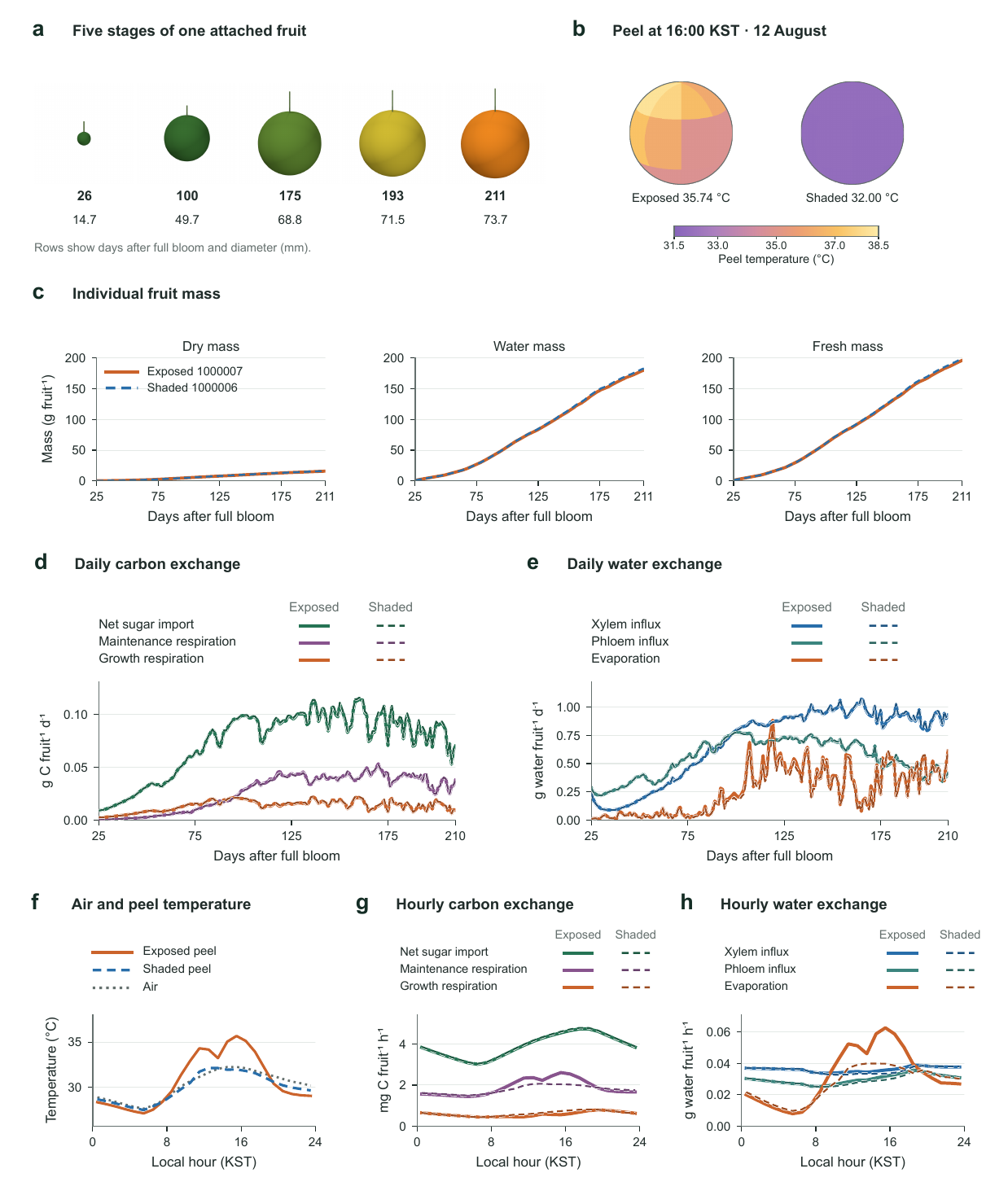}
\caption[Growth, peel temperature and exchange of two individually tracked fruit in Namwon.]{\textbf{Growth, peel temperature and exchange of two individually tracked fruit in Namwon.} \textbf{a,} Five views of fruit 1000001 at 26, 100, 175, 193 and 211 days after full bloom (DAFB). The images share a spatial scale. Fruit diameter follows simulated volume. Peel color follows the ‘Aoshima’ on-tree citrus color index \citep{mitalo}, holding the endpoints outside 130--222 DAFB. \textbf{b,} Of 27 fruit present on 12 August 2016, fruit 1000007 received the most daily direct radiation on the peel (4.68 MJ m$^{-2}$) and fruit 1000006 the least (0.49 MJ m$^{-2}$). The south-facing maps share a scale and show the end of the hottest canopy-mean peel interval in the fruit-bearing simulation (15:00--16:00 KST). At 16:00 KST the whole-peel area-weighted temperatures were 35.74 and 32.00 \degC{}, respectively. A rerun saved the 24 surface cells per fruit at this hour.\protect\newline \textbf{c--e,} Solid and dashed lines follow these same two fruit throughout development. Their exposure labels refer to the ranking on 12 August. Dry, water and fresh mass (c) are midnight stocks plotted on identical scales. At 211 DAFB, exposed and shaded fruit had fresh masses of 196.17 and 199.22 g. Daily net sugar import, maintenance respiration and growth respiration (d) and xylem influx, phloem influx and evaporative loss (e) are totals for each fruit on 186 complete days (25--210 DAFB).\protect\newline \textbf{f--h,} Hourly air and mean peel temperature (f), carbon exchange (g) and water exchange (h) on 12 August. Each hourly value is plotted at the interval midpoint. Losses are shown as positive magnitudes. Phloem water uses the dilute-solution approximation. The paired curves describe two fruit on one tree. This archived run solved fruit energy balance throughout and individual leaf energy balance on 24 January 2016. Figures~\ref{fig:canopy}, \ref{fig:leaf} and \ref{fig:allocation} use hourly individual leaf energy balances. Figures~\ref{fig:leaf} and \ref{fig:allocation} share a January-planted reference tree.}\label{fig:fruit}
\end{figure}

On 12 August, the fruit with greatest and least direct exposure received 4.68 and 0.49~MJ~m$^{-2}$ of direct radiation on the peel. The canopy's hottest interval for mean peel temperature was 15:00--16:00 KST. At 16:00 the area-weighted peel temperatures of these fruit were 35.74 and 32.00~\degC{} (\Fref{fig:fruit}b).

The same organ identities were retained for the flux comparison. Their fresh masses at 211 DAFB were 196.17 and 199.22~g, respectively (\Fref{fig:fruit}c). The temperature difference of 3.74~\degC{} at the selected hour therefore coexisted with a fresh-mass difference of only 3.05~g at that developmental endpoint. Exposure ranking describes the selected day. The daily and hourly trajectories distinguish sugar import, maintenance and growth respiration, xylem and phloem influx, and evaporation (\Fref{fig:fruit}d--h). This run ended on 13 November 2016 for the same reason as the March planting.

The contrast between temperature and mass held for the whole crop. At 211 DAFB the 27 fruit ranged from 175.8 to 199.2~g fresh mass (mean 188.7~g, coefficient of variation 4.9\%) and from 70.7 to 73.7~mm in diameter, and their dry-matter content was 8.1\% in every fruit. Fresh mass followed the date of fruit establishment, which fell on three consecutive days, and was unrelated to the radiation received (correlation with cumulative incident shortwave radiation, $r=-0.12$). The cumulative incident shortwave radiation of individual fruit ranged from 377 to 881~MJ~m$^{-2}$ and the highest temperature reached by any peel cell from 35.0 to 39.7~\degC{}. The xylem water potential at the canopy node stayed between $-0.02$ and $-0.07$~MPa throughout fruit development.

\subsection{Irrigation altered rind strain and the timing of threshold crossing}
\begin{figure}[tbp]
\centering
\includegraphics[width=\linewidth,height=0.70\textheight,keepaspectratio]{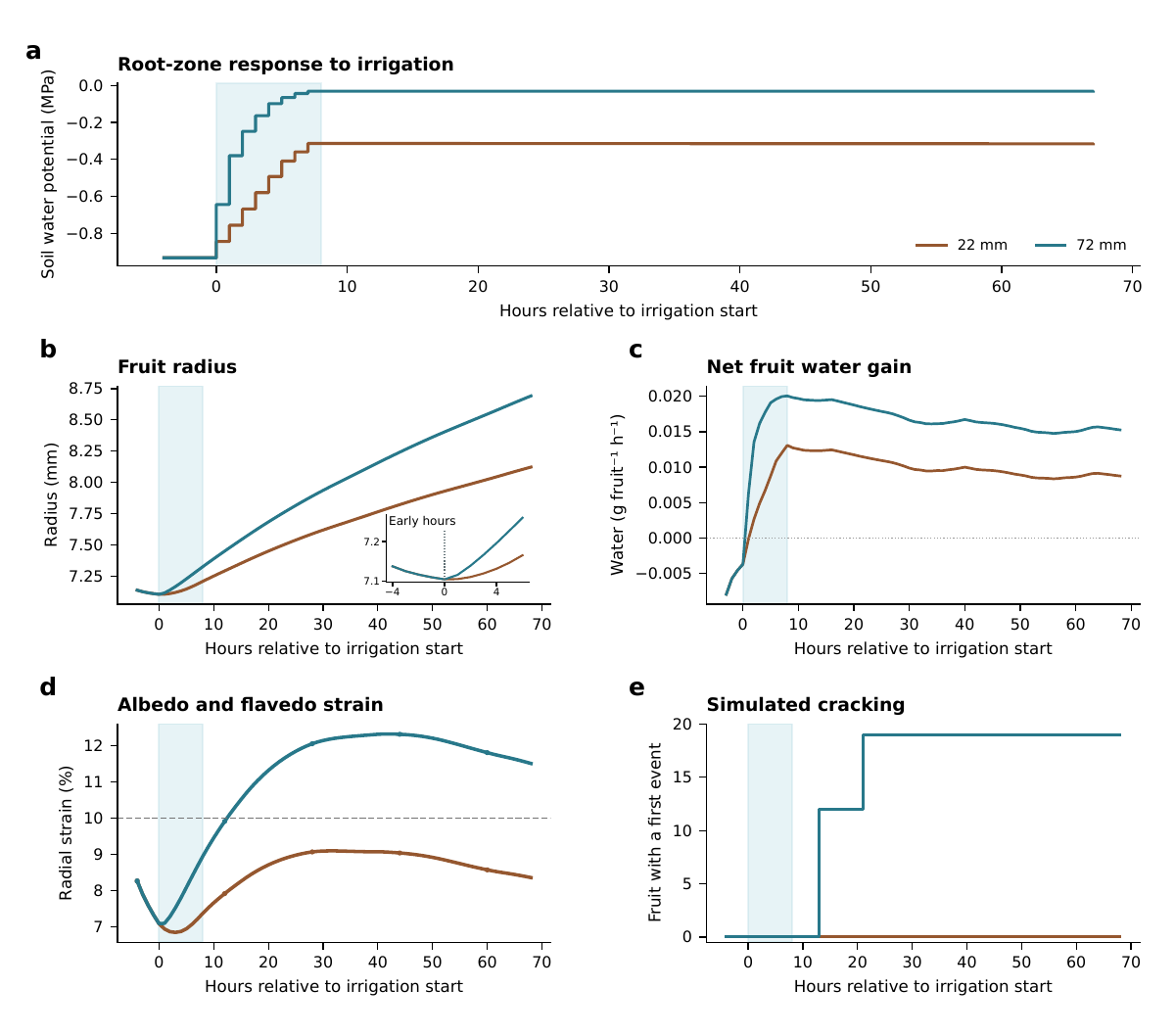}
\caption[Irrigation, fruit water exchange and simulated rind cracking in Namwon.]{\textbf{Irrigation, fruit water exchange and simulated rind cracking in Namwon.} \textbf{a,} Root-zone water potential under identical weather during two eight-hour irrigation treatments. Hour zero is 12 May at 04:00 KST in 2016. Shading marks irrigation. \textbf{b,c,} Radius (b) and net water gain, calculated as vascular water influx minus peel evaporation over each hour (c), for the same fruit (ID 1000001) in both runs. The first radius is the inherited state four hours before irrigation. The inset enlarges the early change in radius. Water fluxes begin with the first full hour under the imposed dry boundary. Of the 19 fruit attached at irrigation, 12 were present before the dry boundary was imposed. \textbf{d,} Albedo and flavedo use a shared actual radius and an adapting reference radius ($\tau=48$~h). The overlapping curves give the same strain in both layers. The horizontal line marks 10\% strain. \textbf{e,} Cumulative number of fruit crossing this threshold for the first time among the 19 attached fruit present at watering. Each flag persists after threshold crossing. An event denotes modeled rind failure at this threshold. The available field measurements do not provide a fracture threshold or an incidence for this Namwon experiment.}\label{fig:rind}
\end{figure}

The two irrigation arms shared 19 attached fruit at watering (\Fref{fig:rind}). Of these, 12 had been attached on the preceding day and 7 were established at the midnight at which the dry-soil boundary was imposed. Fruit 1000001 contracted from 7.137 to 7.104~mm radius during the four hours of imposed soil drying. Vascular water flow was directed out of this fruit during all four hourly intervals. At $\tau=48$~h, 19 fruit in the 72~mm treatment and 0 in the 22~mm treatment crossed the strain threshold. Fruit 1000001 reached the threshold on 12 May at 17:00 KST in the 72~mm treatment. Peak strain for this fruit was 12.32\% after 72~mm and 9.09\% after 22~mm. With 24~h adaptation neither arm had a new event, and with 72~h adaptation each arm had 19. Albedo and flavedo strain coincided throughout.

These crossings belong to the first days after fruit establishment. In the January-planted tree with unrestricted water supply, all 27 fruit crossed the 10\% threshold within 21--22~h of their establishment at $\tau=48$~h and within 19~h at $\tau=72$~h, and none crossed at $\tau=24$~h, where the seasonal maximum was 8.4\%. The seasonal maxima of 12.8\% and 16.1\% occurred at 27--29 DAFB. The index thus responded to the high relative growth rate of newly established fruit, as Eq.~\ref{eq:strain} implies (Supplementary Fig.~S3), and the imposed dry soil suppressed that growth in the 22~mm arm. At the end of the irrigation experiment the relative radial growth rate of fruit 1000001 was 0.16 and 0.22\%~h$^{-1}$ in the 22 and 72~mm arms, on either side of the 0.21\%~h$^{-1}$ that corresponds to 10\% at $\tau=48$~h. This deliberately selected treatment contrast illustrates model behavior in young fruit. The study did not measure orchard cracking incidence.

\subsection{Without a sink limit, fruit number set fruit size}
With 97.6, 47.3 and 14.9 flowers per 100 nodes the January-planted tree formed 32, 16 and 5 flower sites and set 27, 16 and 5 fruit (\Tref{tab:cropload}). The run with 27 fruit repeated the run of \Fref{fig:fruit} on the second computer. It stopped at the same hour, and fruit fresh masses at 211 DAFB agreed with the archived run within 0.1\%. The runs with 16 and 5 fruit passed the harvest of 25 November and are the only Namwon runs that reached a harvest.

Fruit size was inversely related to fruit number and had no upper limit (Supplementary Fig.~S5). On 13 November mean fresh mass was 189~g with 27 fruit, 302~g with 16 and 798~g with 5. At harvest twelve days later the 16 fruit weighed 325~g and the 5 fruit 891~g, with diameters of 87 and 121~mm. The fruit carbon of the tree was almost the same in the three runs, 164, 163 and 148~g~C on 12 November, and 171 and 164~g~C were harvested. The crop took what the tree supplied and divided it among the fruit present. In every run the phloem sugar concentration fell below 0.02~g~g$^{-1}$ in October and gross assimilation fell below respiration from August or September (Supplementary Table~S7, Supplementary Fig.~S1). Fewer fruit delayed the depletion of starch, of which 27, 42 and 94~g~C remained on 12 November. All fruit of the three runs crossed the strain threshold at $\tau$ of 48 and 72~h in the first day after their establishment.

With leaf energy balance in all hours the March planting showed the same response until it stopped on 1 August: its 16 fruit then weighed 86.0~g against 65.8~g for the 26 fruit of the published run. Over the 383 days before floral development the repeated run agreed with the published daily leaf, stem and root carbon within a relative difference of $3\times10^{-11}$. The stop on 1 August was numerical and occurred at the hour at which the run of \Fref{fig:allocation} had stopped (Supplementary Methods).

\begin{table}[tbp]
\caption{\textbf{Crop load changed fruit size but not the fruit carbon of the tree.} January-planted Namwon tree in 2016 with the three flowering densities of \citet{yahata}; configuration of \Fref{fig:fruit}. Fruit values are means with the range among fruit. The run with the highest density stopped on 13 November.}\label{tab:cropload}
\footnotesize
\setlength{\tabcolsep}{3pt}
\begin{tabularx}{\linewidth}{@{}>{\raggedright\arraybackslash}p{58mm}LLL@{}}
\toprule
Flowering density after & Early harvest & Customary harvest (2002) & Customary harvest (2004)\\
\midrule
Flowers per 100 nodes of the profile & 97.6 & 47.3 & 14.9\\
Flower sites; fruit set & 32; 27 & 16; 16 & 5; 5\\
Leaves per fruit, 31 July; 12 November & 8.5; 9.0 & 14.3; 15.9 & 45.8; 58.0\\
Phloem sugar, July; October (g g$^{-1}$) & 0.053; 0.013 & 0.067; 0.014 & 0.110; 0.018\\
Starch, 31 July; 12 November (g C) & 191; 27 & 212; 42 & 252; 94\\
Fruit carbon of the tree, 12 November (g C) & 164 & 163 & 148\\
Fruit fresh mass, 1 August (g) & 68 (63--71) & 90 (86--92) & 141 (140--141)\\
Fruit fresh mass, 13 November (g) & 189 (176--199) & 302 (288--308) & 798 (794--802)\\
Fruit dry mass, 13 November (g) & 15.3 (14.2--16.2) & 25.6 (24.4--26.1) & 74.8 (74.4--75.1)\\
Fruit diameter, 13 November (mm) & 72 (71--74) & 85 (83--85) & 117 (117--117)\\
Dry-matter content, 13 November (\%) & 8.1 & 8.5 & 9.4\\
Fruit fresh mass at harvest, 25 November (g) & -- & 325 (310--331) & 891 (887--895)\\
Harvested fruit; fruit carbon (g C) & -- & 16; 171 & 5; 164\\
End of the run & 13 November, 06:00; sugar of a young shoot exhausted & 1 December (requested) & 1 December (requested)\\
\bottomrule
\end{tabularx}

\end{table}

\subsection{Comparison with observations that were not used for fitting}
Seventeen published quantities were compared with the model (\Tref{tab:independent}). The partition of fruit water and carbon agreed best. At 71 DAFB transpiration took 13\% of the water inflow of simulated fruit and respiration 38\% of the carbon they used, against 19\% and 39\% measured on greenhouse trees \citep{yano2012}; over 30--120 DAFB simulated fruit retained 54\% of the carbon used against 62\% measured \citep{yano2013}. Fruit volume grew by 0.9 and 1.6~cm$^3$~d$^{-1}$ at 71 and 100 DAFB against 0.6 and 1.1~cm$^3$~d$^{-1}$ measured.

Quantities that depend on water status disagreed. Simulated xylem water potential at the fruit stayed between $-0.07$ and $-0.02$~MPa, whereas predawn values of $-0.7$ to $-0.8$~MPa were measured in the greenhouse and lower values in a Namwon orchard \citep{yano2012,yano2014,kang}. No simulated fruit shrank in any hour between 25 and 200 DAFB, whereas measured fruit shrank by about 1~cm$^3$ in the daytime. From September the turgor of simulated fruit stayed at 0.50--0.51~MPa and their osmotic pressure at 0.61--0.69~MPa, which corresponds to 3.9--4.2\% sugar in the fruit water against 9--11~$^\circ$Brix measured in juice.

Quantities that depend on crop load disagreed more strongly. Simulated trees carried 9, 16 or 58 leaves per fruit where 25--30 is the thinning standard for early satsuma mandarin \citep{tachibana2004}. Observed fruit weighed 88--104~g at harvest \citep{ko,yano2013}, and the dry mass of fruit of the cultivar varied only between 17 and 28~g across trees with 35 to 744 leaves per fruit \citep{hirano1975}; simulated fruit reached 15, 26 and 75~g dry mass. Simulated trees bore 4.8--6.6~kg of fruit per m$^2$ of leaf area against 1.0--2.7~kg~m$^{-2}$ observed. At the peak of starch accumulation the dry mass of simulated leaves was 1,026~g~m$^{-2}$, eight times the 123~g~m$^{-2}$ of leaves of bearing trees \citep{yano2013}.

The remaining comparisons concern hazards. On 89 sunny days the daily maximum of the hottest peel cell of the most exposed fruit exceeded the daily maximum of air temperature by 3.2~\degC{} on average, against 10.2~\degC{} for detached, fully exposed fruit \citep{konno2024}. The model sheds unpaid ovaries until 27 DAFB and no fruit afterward, whereas 70\% of young fruit dropped from potted trees of the cultivar \citep{sato2020}. In orchards the cultivar cracks 110--150 DAFB \citep{li2025}; in that period the strain index did not exceed 1.2\% at $\tau=48$~h, and its threshold had been crossed within a day of fruit set.

\begin{table}[tbp]
\caption{\textbf{Model outputs and published observations that were not used for fitting.} Model values are for the January-planted Namwon tree with 27 fruit (run of \Fref{fig:fruit}); where three values are given they refer to the trees with 27, 16 and 5 fruit. DAFB, days after full bloom. Material, conditions, locators and the definition of each observation are given in Supplementary Table~S8.}\label{tab:independent}
\footnotesize
\setlength{\tabcolsep}{3pt}
\begin{tabularx}{\linewidth}{@{}>{\raggedright\arraybackslash}p{56mm}LL@{}}
\toprule
Quantity & Observation & Model\\
\midrule
\multicolumn{3}{@{}l}{\textit{Fruit water and carbon budget}}\\
Transpiration, share of fruit water inflow at 71 DAFB & 19\% \citep{yano2012} & 13\%\\
Respiration, share of fruit carbon use at 71 DAFB & 39\% \citep{yano2012} & 38\%\\
Carbon retained per carbon used, 30--120 DAFB & 0.62 \citep{yano2013} & 0.54\\
Xylem, share of fruit water inflow & 30\% at 71 DAFB \citep{yano2012}; 90\% over four days \citep{yano2014} & 42\% at 71 DAFB; 47\% over 30--120 DAFB\\
Fruit volume growth at 71; 100 DAFB (cm$^3$ d$^{-1}$) & 0.6; 1.06 \citep{yano2012} & 0.93; 1.59\\
\multicolumn{3}{@{}l}{\textit{Water status}}\\
Predawn water potential of xylem or leaves (MPa) & $-0.73$; $-0.79$ \citep{yano2012,yano2014}; $-0.9$ to $-4.0$ \citep{kang} & $-0.04$ ($-0.07$ to $-0.02$), all hours\\
Shrinkage of fruit in the daytime & about 1~cm$^3$ at 71 DAFB \citep{yano2012} & none in any hour, 25--200 DAFB\\
Turgor of fruit tissue from September (MPa) & 1.6 falling to 0.4--0.5, juice sacs \citep{kang} & 0.50--0.51\\
Sugar concentration & 9.4--11.3~$^\circ$Brix \citep{ko,kang,yano2013} & 3.9--4.2\% of fruit water from September\\
\multicolumn{3}{@{}l}{\textit{Fruit size, crop load and leaves}}\\
Fruit fresh mass at harvest (g) & 87.6; 98.9 \citep{ko}; 104.4 \citep{yano2013} & 189 on 13 November, when the run stopped; 325; 891\\
Fruit dry mass (g) & 17 at the heaviest to 28 at the lightest crop load \citep{hirano1975} & 15.3; 25.6; 74.8 on 13 November\\
Leaves per fruit & 25--30, thinning standard \citep{tachibana2004} & 9; 16; 58\\
Fruit fresh mass per leaf area (kg m$^{-2}$) & 2.70 \citep{yano2013}; 1.0--1.1 \citep{hirano1975} & 6.6; 6.4; 4.8\\
Drop of young fruit & 70\% \citep{sato2020} & 16\% of flowers not set at the highest density; no later drop\\
Leaf dry mass per area (g m$^{-2}$) & 123 \citep{yano2013} & 145 at planting; 1,026 at the peak of starch\\
\multicolumn{3}{@{}l}{\textit{Hazards}}\\
Daily maximum of fruit surface minus daily maximum of air temperature (\degC{}) & 10.2, detached exposed fruit \citep{konno2024} & 3.2 (1.2--7.4), most exposed fruit, 89 sunny days\\
Fruit cracking & onset 110--150 DAFB; 5--29\% of fruit \citep{li2025} & strain index at most 1.2\% at 110--150 DAFB ($\tau=48$~h); threshold crossed 21--22~h after fruit set\\
\bottomrule
\end{tabularx}
\end{table}

\subsection{Sensitivity of the leaf and fruit modules}
In the leaf module net assimilation followed the capacity of electron transport and the absorbed radiation (\Tref{tab:sensitivity}, Supplementary Table~S5). A change of $\mp$10\% in $J_{\max}$ changed net assimilation by $-10.2$ and $+9.3$\%, whereas the same change in $V_{\mathrm{cmax}}$ changed it by $-0.2$ and 0.0\%: assimilation was limited by electron transport in nearly every leaf-hour. Leaf respiration consumed 41\% of gross assimilation, and a 10\% change of its rate at 25~\degC{} changed net assimilation by 6.7\%. The maximum stomatal conductance and the water-potential thresholds had no effect because they were never reached. With CO$_2$ at 369~$\mu$mol~mol$^{-1}$, the level of the calibration year, net assimilation was 6.1\% lower and transpiration 7.3\% higher than at 420~$\mu$mol~mol$^{-1}$. No leaf parameter changed the mean difference between leaf and air temperature by more than 0.05~\degC{}; dividing wind speed by five changed it by $+0.17$~\degC{} in the light and $-0.39$~\degC{} in darkness.

In the fruit module with the tree boundary fixed, growth compounded. Fresh mass at 211 DAFB changed by $-40$ and $+66$\% for $\mp$10\% of $V_{\max}$, by $-27$ and $+34$\% for the phloem sugar concentration and by 11--13\% for each respiration coefficient (\Tref{tab:sensitivity}, Supplementary Table~S4). Dry-matter content responded to the yield pressure ($-8.7$ and $+8.7$\%) and to the soluble fraction of dry mass ($+9.7$ and $-8.1$\%), and by less than 5\% to every other parameter. The clock scale, the bulk modulus, the wall extensibility, the solute permeability and the vascular conductivities changed fresh mass by less than 2\%; the elastic term changed it by less than 0.01\%. A pulp warmer by 1~\degC{} gave 7.6\% less fresh mass. In the coupled tree the response to $V_{\max}$ was smaller by an order of magnitude at the end of the season, as reported above for the calibration runs.

\begin{table}[tbp]
\caption{\textbf{Largest responses of the fruit and leaf modules to changes of single parameters.} Fruit: one fruit of the run of \Fref{fig:fruit} integrated with the saved tree boundary. Leaf: 207,192 saved leaf-hours of the January-planted tree solved again. Each cell gives the response to the lower and to the higher setting. All parameters and the remaining outputs are given in Supplementary Tables~S4 and~S5.}\label{tab:sensitivity}
\footnotesize
\setlength{\tabcolsep}{3pt}
\begin{tabularx}{\linewidth}{@{}>{\raggedright\arraybackslash}p{62mm}LLL@{}}
\toprule
\multicolumn{4}{@{}l}{\textit{Fruit module: change (\%) at 211 days after full bloom for $-10\%$; $+10\%$}}\\
Parameter or boundary & Fresh mass & Dry mass & Dry-matter content\\
\midrule
Maximum active uptake $V_{\max}$ & $-$40.2; $+$65.9 & $-$41.7; $+$71.4 & $-$2.6; $+$3.3\\
Boundary: phloem sugar concentration $C_p$ & $-$27.0; $+$33.8 & $-$28.4; $+$36.6 & $-$1.9; $+$2.1\\
Half-saturation $K_M$ & $+$34.6; $-$23.3 & $+$37.9; $-$24.7 & $+$2.4; $-$1.8\\
Reflection coefficient $\sigma_p$ & $+$22.5; $-$12.2 & $+$27.8; $-$15.6 & $+$4.3; $-$3.8\\
Growth respiration $q_g$ & $+$13.0; $-$10.9 & $+$13.7; $-$11.4 & $+$0.6; $-$0.5\\
Maintenance respiration $q_m$ & $+$11.9; $-$10.7 & $+$13.0; $-$11.5 & $+$1.0; $-$1.0\\
Yield pressure $Y$ & $+$11.0; $-$9.1 & $+$1.3; $-$1.2 & $-$8.7; $+$8.7\\
Soluble fraction $z_s$ & $-$10.4; $+$10.6 & $-$1.6; $+$1.7 & $+$9.7; $-$8.1\\
$Q_{10}$ of maintenance respiration & $+$5.0; $-$4.7 & $+$5.0; $-$4.7 & 0.0; 0.0\\
Boundary: pulp temperature ($\mp$1~\degC{}) & $+$7.7; $-$7.6 & $+$8.7; $-$8.6 & $+$1.0; $-$1.0\\
\midrule
\multicolumn{4}{@{}l}{\textit{Leaf module: change over 53 days of the accounting year for the lower; higher setting}}\\
Parameter or forcing & Net assimilation (\%) & Transpiration (\%) & Leaf minus air, day (\degC{})\\
\midrule
$J_{\max,25}$ & $-$10.2; $+$9.3 & $-$6.8; $+$7.0 & $+$0.02; $-$0.02\\
Quantum efficiency $\alpha$ & $-$7.3; $+$6.6 & $-$4.4; $+$4.0 & $+$0.01; $-$0.01\\
$R_{d,25}$ & $+$6.7; $-$6.7 & $+$1.5; $-$1.5 & 0.00; 0.00\\
$\Gamma^*_{25}$ & $+$4.2; $-$4.1 & $-$0.6; $+$0.3 & 0.00; 0.00\\
Marginal water cost $\lambda$ & $-$0.5; $+$0.4 & $-$4.3; $+$4.0 & $+$0.01; $-$0.01\\
$V_{\mathrm{cmax},25}$ & $-$0.2; 0.0 & $+$1.4; $-$0.2 & 0.00; 0.00\\
Forcing: absorbed shortwave radiation & $-$7.1; $+$6.4 & $-$6.6; $+$6.3 & $-$0.09; $+$0.09\\
Forcing: CO$_2$ (378; 462 $\mu$mol mol$^{-1}$) & $-$4.9; $+$4.2 & $+$5.9; $-$5.2 & $-$0.02; $+$0.01\\
Forcing: air temperature ($\mp$1~\degC{}) & $+$2.4; $-$2.8 & $-$2.8; $+$2.7 & $+$0.13; $-$0.13\\
Forcing: wind speed $\times$0.2; $\times$0.5 & $+$0.8; $+$0.3 & $+$5.1; $+$2.1 & $+$0.17; $+$0.07\\
\bottomrule
\end{tabularx}

\end{table}

\section{Discussion}
\model{} joins, in one hourly simulation of a developing citrus tree, three things that earlier models treated separately: the radiation and energy balance of individual leaves and fruit, a biophysical fruit model fed by the carbon and water status of the tree, and injury rules applied to individual organs. ORASIM grew an orange tree with organ-level exchange of carbon and water but without organ energy balance or fruit water relations \citep{qu2012b,qu2012a}. QualiTree, V-Mango, GrapevineXL and FruitCropXL embed process-based fruit models in whole plants, and their published descriptions contain no energy balance of the individual fruit \citep{lescourret2011,boudon2020,zhu2019,bell2025}. Fruit temperature has been resolved in static crowns without growth \citep{saudreau2011,poncedeleon2021}, and frost has entered an FSPM as a plant-level function of air temperature \citep{devries2024}. The statements of priority in the Introduction refer to this integration. The examination reported here shows where the integrated model behaves plausibly and where it does not, and three limits are structural.

\subsection*{Fruit growth lacks a sink limit}
The most consequential result concerns the fruit sink: the fitted clock scale left the developmental decline of active uptake inactive, so that uptake remained proportional to fruit dry mass through the season. With a fixed tree boundary such a fruit grows exponentially, and its final mass responded to $V_{\max}$ four to seven times more than proportionally. In the tree, growth was capped by supply instead: phloem sugar fell by 90--93\% between May and October, final dry mass became almost independent of $V_{\max}$, and the same crop carbon was shared among 27, 16 or 5 fruit. Fruit of the cultivar behave differently. Across a twentyfold range of leaves per fruit their mean dry mass varied between 17 and 28~g \citep{hirano1975}, whereas simulated fruit reached 75~g dry mass and 0.8~kg fresh mass at 58 leaves per fruit. The agreement with the Huangyan dry masses therefore depended on the heavy crop load of the calibration tree, which carried about 12 leaves per fruit, half of the thinning standard \citep{tachibana2004}. The two fitted values describe that source--sink balance and should not be transferred to other crop loads.

The fruit therefore needs a sink limit, either the developmental decline of uptake capacity that the fit switched off or an explicit potential growth as in other tree models \citep{allen2005,lescourret2011}, and its parameters have to be estimated from fruit that grow at low crop load. The tree also needs the physiological drop of young fruit, which removed 70\% of the fruit in a pot experiment with the cultivar \citep{sato2020}.

\subsection*{Fruit and tree water relations}
The water excess of simulated fruit has a simple cause in the model: a fruit takes up water until its osmotic pressure has fallen to the sum of its turgor and the tension of the xylem. Turgor stayed at the yield pressure of 0.5~MPa, a peach value, and xylem water potential stayed above $-0.07$~MPa, because the two-node network has a large conductance and the root zone remained near field capacity. The osmotic pressure at which uptake ceased was therefore 0.6--0.7~MPa, or 4\% sugar in the fruit water, where juice of the cultivar holds 9--11~$^\circ$Brix and bearing trees have predawn water potentials of $-0.7$~MPa or lower \citep{yano2012,kang}. For the same reason simulated fruit never shrank in the daytime, although fruit of satsuma mandarin do so from about 70 days after full bloom \citep{yano2012,yano2014}. The sensitivity analysis pointed to the same quantities: dry-matter content responded to the yield pressure and to the soluble fraction of dry mass and hardly to anything else. Realistic fruit water relations require a plant water potential that responds to transpiration and soil drying, and osmotic and wall properties measured on citrus juice sacs and rind. The shares of transpiration and respiration in the fruit budgets were close to the measured shares, but they rest on a surface conductance of harvested fruit and on assumed respiration coefficients about twice the peach values.

\subsection*{Carbon reserves}
Carbon reserves revealed a second imbalance. Without a feedback from carbohydrate status to photosynthesis and without an upper limit to starch, leaves stored starch until their dry mass per area was eight times that of citrus leaves \citep{yano2013}. These reserves then paid for a crop that the leaves could not support, and from August or September respiration exceeded gross assimilation in every simulated tree. The stops of the integration shortly before harvest have the same origin. A young shoot ran out of soluble sugar while the tree as a whole still held reserves, because a single phloem concentration drained organs with little structural carbon and the model has no rule for an organ that cannot pay its respiration. Leaf respiration also needs checking. It took 41\% of gross assimilation in the leaf module, where a rate fitted to gas-exchange curves measured in the light is applied through day and night. Sink limitation of photosynthesis, a capacity for reserves and a rule for carbon starvation belong to the next version.

\subsection*{Organ microclimate and freeze injury}
The organ energy balances resolved differences among fruit. On one August day peel temperatures of fruit of the same tree differed by 3.7~\degC{} and the hottest peel cell exceeded air temperature by 7.6~\degC{}. They resolved little among leaves at night. Longwave irradiance and wind are the same for all leaves of the model, and the gridded forcing describes a windy cell whose surface behaves as sea. In the winter windows mean night-time leaf temperature therefore stayed within 0.3~\degC{} of air temperature, and in summer the hottest peel cell exceeded daily maximum air temperature by 3~\degC{} where exposed fruit exceeded it by 10~\degC{} \citep{konno2024}. Under a clear sky and in nearly calm air the same leaf energy balance places a leaf 2--3~\degC{} below air temperature, the direction known for exposed leaves in radiation frost \citep{leuning1988,turrell1962}. Injury by freezing and by heat thus cannot be evaluated at organ level with the gridded forcing of a coastal cell. Station records, attenuation of wind, and longwave exchange among canopy elements and the ground are needed \citep{charrier2015}.

Within these limits the freeze module behaved as designed. Injury was decided for each leaf and shoot from assay tables, was carried through the topology to floral sites and gas exchange, and was reported as a probability, so that a realized count of 23 leaves can be read against its expectation of 21 and its interval of 13 to 30. The dose--response, however, rests on one set of chamber tests with potted trees and without reported dispersion \citep{yamada87}. The weight between the November and January responses is a count of cool hours \citep{ebel}; it does not model acclimation and deacclimation, which follow temperature history and carbohydrate status in woody plants \citep{yu2017,charrier2018}. Shoots and buds were exposed to air temperature, floral buds could not be assessed because bud stage was not tracked, and no injury could be estimated between 0 and $-6$~\degC{} because the assays do not cover that range.

\subsection*{The rind-strain index}
The rind-strain index proved to be a measure of relative growth rate over the adaptation time. It peaked in the first days after fruit establishment, when relative growth is fastest, and was below 2\% at 110--150 DAFB, when the cultivar cracks in orchards \citep{li2025}. Splitting of citrus is associated with tree water status, with thin rind and with growth of the pulp against a rind that has ceased to grow \citep{splitting,cronje2013,li2025}. Analyses of surface stress relate cracking to the geometry and growth of the fruit surface \citep{considine1981}, work on sweet cherry attributes it to local properties of the skin and not to bulk water uptake \citep{winkler2016}, and the composition of cell walls changes as fruit ripen \citep{chea2019softening}. An index with one adaptation time and one threshold for the whole season, the same radius for flavedo and albedo and no material property cannot represent these processes. It is retained as a diagnostic of rapid volume change, and its threshold crossings must not be read as cracking incidence.

\subsection*{Scope and further limits}
Other limits follow from the scope of version 0.1.0. One tree was simulated without neighbors, pruning or thinning, although crop load and canopy are managed on individual branches and fruit \citep{kim2025pruning,tachibana2004}. The soil is one store whose water content hardly responded to the tree; field capacity estimated from sensor records and soil moisture predicted from rainfall \citep{kim2026fc,kim2026lstm} could supply a measured lower boundary. Fruit composition is not simulated: sugars follow from a fixed share of dry mass, acids are absent, the pulp is one compartment although composition varies within a fruit \citep{chung2023papaya}, and ripening with its hormonal regulation \citep{oh2018,chung2019aba,chung2025qpb} is outside the model. Fruit photosynthesis, which supplied 14\% of the carbon input of growing fruit in a greenhouse study \citep{yano2012}, is not represented. Of the 101 entries of the parameter list, 41 are assumptions and 39 were transferred from other cultivars or species, among them the photosynthetic capacities and the fruit respiration coefficients. Atmospheric CO$_2$ was set above the level of the calibration year, at which net assimilation in the leaf module is 6\% lower. The comparisons reported here are checks of plausibility against trees of other ages, sites and years. A validation needs measurements on the simulated cultivar and site: leaf gas exchange, organ temperatures, tree water potential, fruit growth at several crop loads and freeze injury after recorded events.

\section*{Conclusions}
\model{} resolves radiation, energy balance and gas exchange for the individual leaves and fruit of a growing satsuma mandarin tree and couples them to fruit water and dry-matter balances, a rind-strain index and organ-level freeze injury. The coupling conserves carbon and water, and published runs were reproduced on a second computer. The examination against published observations shows that three parts must change before the model can be used for prediction: fruit growth needs a sink limit, fruit and tree water relations need realistic tensions and citrus-specific osmotic and wall properties, and organ microclimate needs local forcing and canopy attenuation. The code, the parameter list with its sources and the analyses that led to these conclusions are provided so that each point can be tested.

\section*{Data and code availability}
The companion \model{}~0.1.0 package (\url{https://github.com/oralb/CitrusFSPM}) contains the Julia project and pinned environment, gridded weather inputs and provenance, named scenarios, the data and scripts behind each figure, and an offline canopy viewer.

\section*{Author contribution}
Sun Woo Chung: Conceptualization, Writing -- original draft, Writing -- review \& editing, Coding, Methodology, and Data curation.
\section*{AI statement}
OpenAI GPT-6.2 Astra assisted with code debugging, improving code execution speed and English-language editing.
\section*{Funding}
{\raggedright This research was supported by the Anchor program through the Gwangju Anchor Center, funded by the Ministry of Education (MOE) and the Jeonnam-Gwangju Special Metropolitan City, Republic of Korea (\mbox{2026-anchor-05-011}).\par}
\section*{Competing interests}
The author declares no competing interests.

\bibliographystyle{plainnat}
\bibliography{references}

\end{document}


\begin{flushleft}
{\sffamily\bfseries\Large Supplementary information\par}
\vspace{0.4em}
{\sffamily\bfseries\large CitrusFSPM: a dynamic functional--structural model of satsuma mandarin linking organ microclimate to fruit growth, rind strain and freeze injury\par}
\vspace{0.6em}
Sun Woo Chung
\end{flushleft}

\noindent This file contains Supplementary Note~S1 (survey of earlier models, with Table~\ref{tab:survey} and Table~\ref{tab:smodels}), Supplementary Methods (Sections~S2.1--S2.14, with the parameter list in Table~\ref{tab:parameters}), Supplementary Results (Tables~\ref{tab:fruitsens}--\ref{tab:observations} and Figs.~\ref{fig:supply}--\ref{fig:cropload}) and the references cited here.

\section{Supplementary Note S1: survey of earlier models}

\subsection*{Sources}
The survey used OpenAlex (boolean searches of titles and abstracts, relevance searches, and the lists of works that cite key papers), Europe PMC (abstract and full-text searches, citing works), OpenCitations (titles of citing works), Crossref (keyword queries and resolution of every cited DOI), Semantic Scholar, J-STAGE and HAL, and general web searches in English, Chinese, Japanese, Korean, Spanish, Portuguese and Indonesian. Where an abstract did not settle the question, the full text, the model documentation or, in one case, the deposited model code was read. Table~\ref{tab:survey} lists the query groups and what they returned.

\subsection*{Criteria}
A published model counted against a statement when its description showed, for statement~(i), a citrus plant with explicit organs whose structure develops during the simulation and depends on simulated physiology; for statement~(ii), a plant with explicit organs in which an energy balance of the individual fruit is coupled to a fruit water and dry-matter balance, or in which rind or skin mechanics are simulated; and for statement~(iii), a plant with explicit organs in which frost or freeze injury is represented.

\subsection*{Outcome}
\textit{Statement (i).} One dynamic citrus FSPM was found. ORASIM is an agent-based model of a growing orange tree in three dimensions in which metamer and root agents acquire and exchange carbon and water; it was run for six years at steps of 30~min to 1~h \citep{qu2012b,qu2012a} and is listed among structure--function models in a review of agent-based plant models \citep{zhang2020}. As described in the open-access account, light on a leaf follows from beam geometry and a canopy-level probability of being sunlit, photosynthesis follows an empirical light and temperature response, and organ energy balance, fruit water relations, fruit temperature and cold injury are not represented. The unqualified statement ``first dynamic FSPM of a citrus crop'' would therefore be wrong, and the statement in the main text is restricted to satsuma mandarin and to the processes that ORASIM does not resolve. Other citrus work found was of four kinds: architectural growth models without physiology, static leaf-resolved canopies for radiative transfer \citep{stuckens2009,bailey2019}, lumped process models of phenology, carbon balance and yield \citep{benmechlia1989,bustan1999}, and single-fruit models \citep{orangeoptics}. Reviews of fruit-tree models and of FSPMs list no citrus FSPM \citep{grisafi2022,louarn2020}.

\textit{Statement (ii).} Process-based fruit models have been embedded in whole-plant models several times (Table~\ref{tab:smodels}): QualiTree \citep{lescourret2011,rahmati2018}, its combination with an apple architectural model \citep{pallas2016}, V-Mango \citep{boudon2020}, GrapevineXL \citep{zhu2019,yang2023}, FruitCropXL \citep{zhu2024fruitcropxl,bell2025} and a tomato plant model \citep{baldazzi2013}. The unqualified statement ``first whole-tree FSPM of fruit quality'' would therefore be wrong. Two elements of \model{} were not found in any of these descriptions: an energy balance of the individual fruit that is coupled to its growth in a developing canopy, and a rind-strain index driven by the simulated fruit water balance. Fruit temperature has been computed for fruit positions in static three-dimensional canopies without fruit growth \citep{saudreau2007,saudreau2011,poncedeleon2021}. The sources cited for FruitCropXL describe ray tracing, leaf gas exchange, water transport, carbon allocation and a biophysical fruit module, and no fruit energy balance; a full journal description of that model was not available at the time of the survey. In composition \model{} does less than QualiTree and V-Mango, which simulate sugars or acids.

\textit{Statement (iii).} Dynamic models of frost hardiness and freeze damage with effects on growth, survival or yield are numerous outside FSPMs \citep{leinonen1996,kellomaki1995,chuine2001,bergjord2008,ferguson2011,charrier2018}, a crop model of orange includes freeze damage \citep{benmechlia1989,tubiello2002} and an index model rates freeze risk of satsuma mandarin \citep{ebel}. Within FSPMs one case was found: an evolutionary FSPM of an alpine herb in which a logistic function of daily minimum air temperature, with a fixed temperature of 50\% damage, removes leaf biomass and kills whole plants \citep{devries2024}; this description rests on the code deposited with that article. No FSPM of a woody or fruit species with freeze injury was found, and no model of citrus that resolves freeze injury by organ. The statements ``first mechanistic model of cold stress'' and ``first citrus model with freeze damage'' would be wrong. The injury step of \model{} is a dose--response taken from freezing assays, which is the empirical class in the typology of \citet{charrier2026}, and only freeze injury is represented.

\begin{table}[H]
\caption{\textbf{Query groups of the literature survey (1 December 2026).} Counts are records returned and, in parentheses, records that met the criteria of the Note. Citrus terms: citrus, orange tree, mandarin, satsuma, lemon, grapefruit and their equivalents in the other languages.}\label{tab:survey}
\footnotesize
\begin{tabularx}{\linewidth}{@{}P{24mm}P{30mm}LP{38mm}@{}}
\toprule
Statement & Source & Query group & Result\\
\midrule
(i) Citrus FSPM & OpenAlex, titles and abstracts & Citrus terms with ``functional-structural'' or FSPM; with virtual plant, tree, orchard or canopy; with L-system, GroIMP, OpenAlea, GreenLab or AMAP; with tree architecture or growth simulation; with agent-based, metamer, phytomer or growth unit; with ray tracing; with three-dimensional canopy light interception or photosynthesis; with platform names (RATP, MAESPA, YPLANT, Helios, QualiTree, L-Py) & 26 (2, ORASIM); 7 (0; static canopies); 7 (0); 6 (2, ORASIM); 5 (2, ORASIM); 5 (0; static canopies); 4 (0); 15 (0)\\
 & OpenAlex, Europe PMC, OpenCitations & Works citing ORASIM, L-PEACH, MAppleT, V-Mango, QualiTree, the kiwifruit vine model, Helios, the Virtual Plant Laboratory, and four reviews & About 2,300 citing records screened by title; ORASIM only\\
 & J-STAGE, web & Japanese, Chinese, Korean, Spanish, Portuguese and Indonesian equivalents; thesis and software names & Architectural and static models; no further FSPM\\
(ii) Fruit model in a plant model & Europe PMC, OpenAlex, Semantic Scholar, web & ``functional-structural'' with fruit quality; biophysical or virtual fruit model with tree or vine; fruit temperature with three-dimensional canopy; sunburn models; cracking or splitting models coupled to plants; citrus sugar or quality prediction; works citing \citet{fishman} (all 94 from 2019, and 37 earlier works selected by keyword) & About 80 topical queries; the models of Table~\ref{tab:smodels}; no fruit energy balance coupled to fruit growth; no rind or skin mechanics in a plant model\\
(iii) Freeze injury & OpenAlex, Crossref, Europe PMC, J-STAGE, HAL, web & ``functional-structural plant model'' with frost, frost damage, cold hardiness, freezing injury, chilling injury or winter hardiness; GroIMP or L-system with frost; platform and model names with frost terms; bud or leaf temperature with frost in three-dimensional models; citrus freeze damage or freeze risk models; Japanese, Chinese and Korean equivalents & About 185 queries and look-ups; one FSPM with frost damage \citep{devries2024}; no FSPM of a woody species; one citrus crop model and one citrus index model with freeze damage\\
\bottomrule
\end{tabularx}
\end{table}

\begin{table}[H]
\caption{\textbf{Earlier models examined against the three statements.} Entries follow the cited descriptions; n.d., not described in the sources read. E, energy balance of the individual fruit; W, fruit water balance; C, fruit carbon or dry-matter balance; Q, sugars or acids simulated; M, rind or skin mechanics; F, frost or freeze injury.}\label{tab:smodels}
\footnotesize
\setlength{\tabcolsep}{3pt}
\begin{tabularx}{\linewidth}{@{}P{37mm}P{19mm}P{33mm}P{9mm}L@{}}
\toprule
Model and source & Crop & Structure & E W C Q M F & Remarks\\
\midrule
\multicolumn{5}{@{}l}{\textit{Citrus}}\\
ORASIM \citep{qu2012b,qu2012a} & Orange & Dynamic 3D; metamer and root agents & -- -- C -- -- -- & Empirical photosynthesis; canopy-level sunlit probability; six-year runs\\
Orchard radiative transfer \citep{stuckens2009} & Sweet orange & Static 3D, every leaf explicit & -- -- -- -- -- -- & Ray-traced canopy reflectance; no growth\\
Helios \citep{bailey2019} & Orange, lemon (geometry) & Static procedural 3D & -- -- -- -- -- -- & Framework with organ energy balance and gas exchange; no citrus growth model\\
Citrus crop model \citep{benmechlia1989} & Orange & None & -- -- C -- -- F & Daily; crop-level freeze damage; full text not read\\
CITROS \citep{bustan1999} & Grapefruit & None & -- -- C -- -- -- & Supply and demand of photoassimilate\\
Fruit digital twin \citep{orangeoptics} & Orange & Single fruit & E -- -- Q -- -- & Finite-element heat transfer; empirical growth and composition\\
Freeze-risk index \citep{ebel} & Satsuma mandarin & None & -- -- -- -- -- F & Index of preceding cool hours; injury classes\\
\multicolumn{5}{@{}l}{\textit{Fruit models in plant models}}\\
QualiTree \citep{lescourret2011,rahmati2018} & Peach, apple & Fruiting units; architecture prescribed & -- W C Q -- -- & Daily; sugars and sweetness; leaf temperature per fruiting unit\\
MAppleT with QualiTree \citep{pallas2016} & Apple & 3D, generated then prescribed & -- n.d. C -- -- -- & Fruit mass per shoot\\
V-Mango \citep{boudon2020} & Mango & Dynamic 3D & -- W C Q -- -- & Daily; carbon balance at the fruiting branch; light per branch from measured gap fractions\\
GrapevineXL \citep{zhu2018,zhu2019,yang2023} & Grapevine & 3D & -- W C Q -- -- & Hourly; ray tracing; fruit at air temperature; sugar as a fixed share of dry-matter gain\\
FruitCropXL \citep{zhu2024fruitcropxl,bell2025} & Apple, grapevine & 3D, static or dynamic & n.d. W C n.d. -- -- & Hourly; ray tracing; biophysical fruit module; coupled to a soil water model\\
Tomato plant model \citep{baldazzi2013} & Tomato & Dynamic 3D & -- W C -- -- -- & Fruit on trusses; hydraulic architecture\\
L-PEACH \citep{allen2005,dasilva2011} & Peach & Dynamic 3D & -- -- C -- -- -- & Fruit dry mass; xylem circuit\\
Kiwifruit vine model \citep{cieslak2011} & Kiwifruit & Dynamic 3D & -- -- C -- -- -- & Fruit dry mass\\
\multicolumn{5}{@{}l}{\textit{Fruit temperature in three-dimensional canopies}}\\
Apple crown \citep{saudreau2007,saudreau2011} & Apple & Static 3D, digitized trees & E -- -- -- -- -- & Fruit surface elements; no growth\\
Vineyard \citep{poncedeleon2021} & Grapevine & Static 3D & E -- -- -- -- -- & Berry temperature with heat storage; no growth\\
\multicolumn{5}{@{}l}{\textit{Frost and freeze injury}}\\
Evolutionary FSPM \citep{devries2024} & \textit{Dianthus} & Dynamic 3D & -- -- -- -- -- F & Plant-level logistic function of daily minimum air temperature\\
Hardiness and damage models \citep{leinonen1996,kellomaki1995,ferguson2011,charrier2018} & Forest trees, grapevine, walnut & None & -- -- -- -- -- F & Acclimation dynamics; air temperature; populations of organs\\
\model{} (this study) & Satsuma mandarin & Dynamic 3D & E W C -- M F & Hourly; strain index, not a fracture model; assay-based injury by organ\\
\bottomrule
\end{tabularx}
\end{table}

\section{Supplementary Methods: model description}
The description follows the source code of \model{}~0.1.0. File names refer to the package. Symbols are defined where they first appear and parameter values are listed in Table~\ref{tab:parameters}.

\subsection{State, time stepping and stopping rules}
The plant state consists of the structural carbon $B_i$, soluble sugar $S_i$ and starch $Z_i$ of every vegetative organ $i$ (g~C), and of the water mass $W$, dry mass $D$ and turgor $P_f$ of every fruit. Xylem water potential is quasi-steady and vegetative tissues have no water storage. Weather is supplied hourly and held constant within the hour. The state is advanced by forward Euler steps of at most 300~s. A step is rejected and halved when one of the following fails: a single root of the phloem balance (Section~\ref{sec:carbon}) with a residual below $10^{-10}$~g~C~h$^{-1}$; enough soluble sugar in every organ at the start of the step to pay its respiration and export; non-negative pools; finite and non-negative fruit turgor; a fruit sugar outflow that does not exceed its soluble sugar; and closure of the carbon and water ledgers within $10^{-8}$ and $10^{-7}$~g per step. When the step falls below 0.01~s the run stops and records the cause. There is no rule for the death or abscission of an organ that cannot pay its respiration. Light is traced for every hour with the geometry of the day. At midnight the model decides flushes, shoot births, flower development, fruit set, harvest and leaf abscission, updates leaf area from leaf structural carbon and rebuilds the geometry and the hydraulic network.

Two kinds of numerical stop occurred in this study. Runs in which every leaf solved its energy balance in every hour and which carried more than 200 leaves stopped at 13:00 KST on 1 August 2016. In that hour (wind 0.50~m~s$^{-1}$, global radiation 858~W~m$^{-2}$) the residual of the leaf energy balance of leaves near 40~\degC{} could not be reduced below its tolerance of $10^{-7}$~W~m$^{-2}$; it stalled at 1.0--1.2~$\times~10^{-7}$~W~m$^{-2}$, which is the resolution of the nested stomatal optimization, and every trial phloem concentration was therefore rejected. The other kind was the exhaustion of the soluble sugar of a young shoot shortly before harvest in the runs with the highest flowering density (Results of the main text).

\subsection{Initial tree, architecture and vegetative development}
The initial tree has 76.0~g dry mass (34.4~g~C): a 0.10~m rootstock segment, a 0.475~m scion axis with 25 nodes and 25 leaves of 31.4~cm$^2$, a root crown and roots. The total is the dry mass of one-year-old nursery trees of the cultivar \citep{yano2018}; the partition among organs and the sugar and starch contents were taken from three-year-old potted trees of the cultivar \citep{shimizu1976,shimizu1978} and the carbon fractions of dry mass from sweet orange \citep{nogueira2023}. Leaves are flat ellipse-like polygons of 16 triangles with a length-to-width ratio of 2.25 \citep{ko}, inserted at 60$^\circ$ from the axis with a divergence of 135$^\circ$ \citep{khan2008}.

The first flush occurs when the sum of daily mean temperature above 7.6~\degC{} since planting reaches 109~\degC~d. It forms three shoots at the three uppermost nodes. Each shoot flushes once, 833~\degC~d above 9.0~\degC{} after its own emergence \citep{cifuentes2017}, and then bears a terminal successor and, if it emerged in an earlier calendar year, a subterminal successor. Shoot length and node number depend on the day of year of emergence: 0.195~m and 11 nodes before day 180, 0.246~m and 13 nodes from day 180 to 239, and 0.126~m and 9 nodes from day 240 \citep{mizuta1998}. Insertion angles are drawn between 35$^\circ$ and 75$^\circ$ \citep{okudai1994} from a fixed pseudo-random sequence. One leaf forms at each node. A new organ starts with 1/35 of its target structural carbon and proportional sugar and starch; this carbon and a growth respiration of 0.25~g~C per g structural carbon are taken at once from the soluble sugar of the trunk. If the trunk cannot pay, the shoot is not formed and is not retried.

The potential structural carbon of a new leaf rises linearly with the sum of hourly air temperature above 8~\degC{} up to 150~\degC~d, and growth is the smaller of the potential deficit and the available sugar divided by $1+c_g$. Leaf area is structural carbon divided by a constant carbon mass per area (55~g~C~m$^{-2}$), with a ceiling of 31.86~cm$^2$. Photosynthetic capacity per area is constant from emergence, falls linearly between 700 and 730 days and the leaf is shed at 730 days. Stems grow toward a target structural carbon along a 35-day ramp; stems and roots then grow at a potential rate proportional to their structural carbon within calendar windows (stems 1~March to 31~October, roots 1~February to 30~November) on days with a mean temperature of at least 5~\degC{}. Stem length scales with structural carbon up to the template length and stem radius with the square root of the excess.

\subsection{Radiation}
The sun direction is computed for the mean time of the sunlit minutes of each hour. The sky is divided into 48 patches of equal solid angle (four zenith rings by twelve azimuth sectors) of uniform radiance. Total and diffuse PAR energy of the weather record are converted to photons with 4.48~$\mu$mol~J$^{-1}$, which corresponds to equal photon numbers in 30 bands of 10~nm between 400 and 700~nm. For each band 2,000 direct and 2,000 diffuse rays are traced through the leaf mesh with Lambertian reflection and transmission and up to 16 scattering events \citep{VPL}. Leaf reflectance and transmittance per band were digitized from spectra of sweet-orange leaves \citep{stuckens2009}; a specular term of 0.040 was added to reflectance after the leaf model of \citet{bousquet2005}. Absorbed PAR of a leaf is the sum over bands per one-sided leaf area. The non-PAR shortwave radiation (global minus PAR) is distributed over 46 bands between 700 and 2,475~nm according to a reference solar spectrum; these bands carry 90.5\% of the non-PAR energy of that spectrum and the remainder is not absorbed. Their leaf optical properties were digitized from an orange leaf \citep{gausman1970}. The scene is one isolated tree without a ground surface, and the mesh that shades leaves contains leaf blades only. Fruit radiation is computed separately (Section~\ref{sec:fruitheat}).

\subsection{Leaf gas exchange}
Net assimilation $A$ ($\mu$mol~m$^{-2}$~s$^{-1}$) follows \citet{farquhar1980}:
\begin{align}
A &= \min(A_c,A_j)-R_d, &
A_c &= V_c\,\frac{c_i-\Gamma^*}{c_i+K_c\,(1+O/K_o)}, &
A_j &= \frac{J}{4}\,\frac{c_i-\Gamma^*}{c_i+2\Gamma^*},\\
J &= \frac{\alpha I\,J_{\max}}{\alpha I+J_{\max}}, &
R_d &= R_{d,25}\,Q_{10}^{(T_l-25)/10}, &&
\end{align}
where $c_i$ is the intercellular CO$_2$ mole fraction, $I$ the absorbed photon flux of the leaf and $T_l$ the leaf temperature. $V_c$ and $J_{\max}$ follow a peaked Arrhenius response to temperature, and $\Gamma^*$, $K_c$ and $K_o$ an Arrhenius response. The capacities at 25~\degC{}, $R_{d,25}$, the quantum efficiency $\alpha$ and the temperature coefficients are those reported by \citet{fan2026}, who measured six-year-old trees of another citrus species; the electron transport equation used here is a rectangular hyperbola and differs from the non-rectangular form of that study. Mesophyll and boundary-layer conductances are not represented in the gas path.

Stomatal conductance follows the optimization criterion of \citet{cowan1977} in the form used by \citet{fan2026}. The model finds numerically the $c_i$ that maximizes $A-E/\lambda$, with $E=g_s D_l/P$ and $g_s=1.6A/(c_a-c_i)$, where $D_l$ is the leaf-to-air vapor pressure difference, $P$ air pressure, $c_a$ the CO$_2$ mole fraction of the air and $\lambda$ the marginal water cost of carbon gain. Conductance is then bounded and reduced by leaf water potential $\psi_l$:
\begin{equation}
g_s=\min\!\big(\max(1.6A/(c_a-c_i),\,g_{\min}),\,g_{\max}\big)\;\min\!\Big(\max\Big(\frac{\psi_l-\psi_{\mathrm{close}}}{\psi_{\mathrm{open}}-\psi_{\mathrm{close}}},0\Big),1\Big).
\end{equation}
In darkness $g_s$ is $g_{\min}$ times the water-potential factor. The upper bound and the water-potential factor are assumptions of this model.

\subsection{Leaf energy balance}
Leaf temperature is the root of Eq.~1 of the main text. Absorbed shortwave radiation is the sum of absorbed PAR and near-infrared energy. The longwave terms are the downward and upward irradiances of the weather record; because the two faces of a leaf together receive their sum whatever the leaf orientation, absorbed longwave radiation is the same for all leaves. The sensible heat conductance of both faces is
\begin{equation}
g_H=2\rho c_p\Big(0.003\sqrt{u/w}+\frac{0.5\,D_h\,\mathrm{Gr}^{0.25}}{w}\Big),\qquad \mathrm{Gr}=1.6\times10^{8}\,|T_l-T_a|\,w^3,
\end{equation}
with air density $\rho$, specific heat $c_p$, wind speed $u$ of the weather record at 2~m, leaf width $w$ and the molecular diffusivity of heat $D_h$ \citep{leuning1995}. The code uses $D_h=2.12\times10^{-5}$~m$^2$~s$^{-1}$ where the transcription it cites gives $2.15\times10^{-5}$; the difference lowers the free-convection term by 1.4\%. Saturation vapor pressure is $0.6108\exp[17.27\,T/(T+237.3)]$~kPa. The balance is solved by bisection between $-5$ and 49.85~\degC{} to a residual of $10^{-7}$~W~m$^{-2}$, with gas exchange evaluated at every trial temperature; when the freeze module is active and the root is colder than $-5$~\degC{} the bracket is extended to $-12$~\degC{} and the leaf-hour is flagged. When the energy balance is not solved (Table~2 of the main text), gas exchange uses air temperature.

\subsection{Carbon pools, phloem exchange, reserves and respiration}\label{sec:carbon}
Each vegetative organ exchanges sugar with one phloem pool at the rate
\begin{equation}
L_i=G_i\big(S_i/M_i-f_C\,C_p\big),
\end{equation}
positive toward the phloem, where $G_i$ (g water~h$^{-1}$) and $M_i$ (g water) are an exchange conductance and a concentration scale, both proportional to $B_i$, $f_C=0.4$ and $C_p$ is the phloem sugar concentration (g sugar per g water). $C_p$ is the single root in $[0,0.3]$ of
\begin{equation}
\sum_i L_i(C_p)=f_C\sum_{k}U_{s,k}(C_p),
\end{equation}
where $U_{s,k}$ is the sugar import of fruit $k$ (Section~\ref{sec:fruit}). Without fruit, $C_p=\sum_i G_iS_i/M_i\big/(f_C\sum_i G_i)$. Phloem pathway resistance and a transit pool are not represented.

Within an organ, sugar present at the start of a step pays in this order: respiration $R_i$ and positive export; starch storage; structural growth. Storage and mobilization are
\begin{equation}
\mathit{St}_i=k_s\max(S_i-s^*B_i,0),\qquad \mathit{Mo}_i=k_m\max(s^*B_i-S_i,0),
\end{equation}
limited by the available sugar and starch, with a sugar target $s^*$ per unit structural carbon. Structural growth is the smaller of the potential rate and the remaining sugar divided by $1+c_g$, and growth respiration is $c_g$ times growth. The balance of sugar is
\begin{equation}
\frac{dS_i}{dt}=A_i-R_i-L_i-\mathit{St}_i+\mathit{Mo}_i-(1+c_g)\frac{dB_i}{dt},
\end{equation}
with $A_i$ the gross assimilation of a leaf. Assimilation, mobilized starch and imported sugar become available in the next step. Leaf respiration is $R_d$ at leaf temperature. Respiration of stems and roots is $m_i B_i\,Q_{10}^{(T_a-20)/10}$ at air temperature. Starch has no upper limit and carbohydrate status does not feed back on photosynthesis. Shoot births, flower development and fruit set are paid from the soluble sugar of the trunk only.

\subsection{Xylem water transport and soil water}
The hydraulic network has two nodes. Node~1 carries the roots and root crown at ground level. Node~2 carries the trunk, shoots, all leaves and all fruit at the leaf-area-weighted mean height of the leaves. The root and axial conductances are equal and proportional to leaf area, $K=500\,A_L/0.06$~g~h$^{-1}$~MPa$^{-1}$ with $A_L$ in m$^2$. The heads $h_1$ and $h_2$ satisfy
\begin{equation}
K(\psi_s-h_1)=K(h_1-h_2)=\sum_{\mathrm{leaves}}E_j+\sum_{\mathrm{fruit}}(U_{x,k}+U_{p,k}),
\end{equation}
and the water potential of an organ is its head minus 0.0098~MPa per meter of height. The system is solved by a damped Newton iteration together with gas exchange and the fruit flows.

Soil water is one store of depth $z_r=0.30$~m. In each hour rain and irrigation infiltrate up to 10.3~mm~h$^{-1}$ and up to saturation, and the excess runs off. Water above field capacity drains at a rate that rises linearly from zero at field capacity to 10.3~mm~h$^{-1}$ at saturation. Soil water potential $\psi_s$ is interpolated in a retention table of 18 points between $-1.5$ and 0~MPa, taken for a volcanic-ash soil of 170~g~kg$^{-1}$ organic matter \citep{jejuares2008}, with saturation at the porosity of a volcanic-ash soil \citep{park2020} and the rate limits at a measured saturated conductivity \citep{parkkang2019}. Root uptake is divided by a ground area of 6.9~m$^2$, the spacing of mature greenhouse trees \citep{yano2022}. Soil evaporation and soil temperature are not represented. In the Huangyan simulations soil water potential is fixed.

\subsection{Flowering, fruit set and harvest}
Flower sites are placed on nodes of the shoots that emerged in the previous spring. Their number is the flowering density per 100 nodes of the chosen profile \citep{yahata} times the number of such nodes, rounded. Floral development starts when the sum of daily mean temperature above 7.6~\degC{} since 1~January reaches 109~\degC~d. Development then follows the progress of the sum above 6.9~\degC{} between that day and 310.8~\degC~d; intermediate stages are reached at fractions 0.34, 0.55 and 0.80 of that progress \citep{schneider}. Each day the buds request the carbon that corresponds to the thermal progress, and a flower opens when its payment is complete. A flower costs 0.054~g~C retained, 0.015~g~C growth respiration and 0.031~g~C other respiration \citep{bustan}; the trunk pays after reserving its own maintenance respiration of the next hour. Full bloom is the day on which at least half of the flowers of the cohort have opened. Petals are shed three days after opening and 0.046~g~C goes to litter. From 25 days after its own opening an ovary requests 0.077~g~C at each midnight; unpaid ovaries retry until 27 days after full bloom and are then shed. A new fruit has 0.215~g dry mass and 0.839~g water; the water enters the ledger as an external input. Later physiological drop and thinning are not represented, the first calendar year is fruit-free, and all fruit are removed on 25~November.

\subsection{Fruit water and dry-matter balance}\label{sec:fruit}
The fruit module follows \citet{fishman}. With fresh mass $W+D$ in g, the surface area is $A_f=5.286\,(W+D)^{0.6595}$~cm$^2$ \citep{hikida2006}, and the xylem and phloem conductances are $K_x=a_xA_fL_x$ and $K_p=a_pA_fL_p$. The flows of water are
\begin{align}
U_x&=K_x\,(\psi_x-P_f+\pi_f),\\
U_p&=K_p\,\big[\psi_x+\pi_p-P_f-\sigma_p(\pi_p-\pi_f)\big],
\end{align}
where $\psi_x$ is the xylem water potential at the fruit and $\sigma_p$ the reflection coefficient of the phloem pathway. Osmotic pressures are $\pi=RT\,C/M_s+\pi_0$ with $R=83$~cm$^3$~bar~mol$^{-1}$~K$^{-1}$, $M_s=180$~g~mol$^{-1}$ and constant backgrounds $\pi_0$ of 0.1~MPa in the fruit and 0.05~MPa in the phloem. The fruit sugar concentration is $C_f=z_sD/W$ with a fixed soluble fraction $z_s=0.45$. Sugar import is
\begin{equation}
U_s=D\,V_{\max}\frac{C_p}{K_M+C_p}\,f(a,T,s)+(1-\sigma_p)\frac{C_p+C_f}{2}\,U_p+a_pA_f\,p_s\,(C_p-C_f),
\end{equation}
with the multiplier $f$ of Eq.~5 of the main text. That multiplier is the complement of the time course of the phloem reflection coefficient in a tomato fruit model, $1-\sigma=\exp(-1.69\times10^{-6}\,tt^2)$ with thermal time $tt$ in hours and a $Q_{10}$ of 1.4 around 21~\degC{} \citep{devisser}; in that model it scales mass flow, the osmotic term and active uptake, whereas here it scales active uptake only, $\sigma_p$ stays constant, and a scale $s$ multiplies time. The age $a$ counts from the creation of the fruit plus 25 days. Respiration is $R_m=q_m D\,Q_{10}^{(T-20)/10}$ and $R_g=q_g\max(U_s-R_m,0)/(1+q_g)$, and the balances are Eqs.~3 and~4 of the main text. $T$ is the hourly mean pulp temperature.

At fruit set turgor is given by the algebraic pressure balance of \citet{fishman}. Afterward it is integrated with the water and dry-matter balance,
\begin{equation}
dP_f=\epsilon\,\big[d\ln V-\phi\max(P_f-Y,0)\,dt\big],\qquad V=(W+D)/\rho_f,
\end{equation}
using the exact logarithm of the accepted volume change and a trapezoidal rule for the irreversible term with an implicit end point \citep{ortega}. The calibration search (Fig.~2b) used the algebraic balance throughout.

Of the 23 parameters of the fruit module, the conductivities, area fractions, $\sigma_p$, $p_s$, $K_M$, $\phi$ and $Y$ are the peach values of \citet{fishman}; the surface area relation is that of mature tangor fruit \citep{hikida2006} and the surface conductance to water vapor is the reciprocal of the resistance of harvested sweet orange \citep{benyehoshua1985}; $q_g$, $q_m$, $Q_{10}$, $z_s$, $M_s$ and the background osmotic pressures are assumptions that differ from the peach values (Table~\ref{tab:parameters}); $V_{\max}$ and $s$ were fitted.

\subsection{Fruit heat balance and surface water loss}\label{sec:fruitheat}
The fruit is a sphere of radius $r=(3V/4\pi)^{1/3}$ with 24 surface cells (three latitude bands by eight longitude sectors) and one pulp node. For each cell the absorbed shortwave radiation is $(1-0.63)$ times the sum of the direct beam, the diffuse radiation weighted by the sky view of the cell and the upwelling shortwave radiation weighted by its ground view. The direct beam reaches a cell when a ray toward the sun is not blocked by leaves, wood, petioles or other fruit; view factors are computed with the same obstacles. Longwave absorption is 0.98 times the downward and upward irradiances weighted by the two view factors plus black-body radiation at air temperature for the remaining view, and emission is $0.98\,\sigma T^4$ \citep{orangeoptics}. Convection uses a sphere correlation, $\mathrm{Nu}=2+(0.4\,\mathrm{Re}^{1/2}+0.06\,\mathrm{Re}^{2/3})\,\mathrm{Pr}^{0.4}(\mu/\mu_s)^{1/4}$ \citep{whitaker1972}, with the wind speed of the weather record. Heat is conducted between neighboring cells and between each cell and the pulp node, with the thermal properties of orange rind and pulp \citep{thermalorange} and a rind share of fresh mass that follows the date (Fig.~1 of \citealp{chen}). The surface water loss of a cell is its share of
\begin{equation}
E=A_f\,g_v\,\max\!\big[H_f\,\rho_v^*(T_{\mathrm{cell}})-h_a\,\rho_v^*(T_a),\,0\big],
\end{equation}
with the saturation vapor density $\rho_v^*$, the relative humidity of the air $h_a$, an internal humidity $H_f=0.98$ and the surface conductance $g_v$. The same loss enters the latent heat term and Eq.~4 of the main text. The balance is integrated implicitly in four steps per hour.

\subsection{Rind-strain index}
After each hour the reference radius is updated, $r_0\leftarrow r_0+(1-e^{-1/\tau})(r-r_0)$, and the index is $\varepsilon=(r-r_0)/r_0$ with the updated reference. If the radius grows exponentially, $r_{n+1}=e^{g}r_n$, the ratio $q_n=r_{0,n}/r_n$ obeys $q_{n+1}=e^{-g}\big[e^{-1/\tau}q_n\big]+(1-e^{-1/\tau})$ and converges to $q_\infty=(1-e^{-1/\tau})/(1-e^{-g}e^{-1/\tau})$. The index converges to
\begin{equation}
\varepsilon_\infty=\frac{1}{q_\infty}-1=\big(1-e^{-g}\big)\frac{e^{-1/\tau}}{1-e^{-1/\tau}}\approx g\,(\tau-\tfrac12),
\end{equation}
which is Eq.~7 of the main text. The index therefore measures the relative radial growth rate over a window of about $\tau$ hours. A threshold of 0.10 corresponds to steady relative radial growth of 0.43, 0.21 and 0.14\%~h$^{-1}$ for $\tau$ of 24, 48 and 72~h, or to relative volume growth of 31, 15 and 10\% per day. The index contains no material property of the rind.

\subsection{Freeze injury}
A freeze episode of an organ is a run of consecutive hours below 0~\degC{}. After four hours (two hours for flushing buds) the warmest temperature of the last four (two) hours is compared with mortality tables. For leaves and shoots the tables are the irrigated controls of chamber tests in mid November and mid January on three-year-old potted trees of the cultivar \citep{yamada87}: fractions killed at $-6$, $-8$ and $-10$~\degC{} in November (old leaves 0.78, 1, 1; new leaves 0.21, 1, 1; shoots 0.26, 0.76, 1) and at $-8$, $-10$ and $-12$~\degC{} in January (old leaves 0.94, 1, 1; new leaves 0, 0.85, 1; shoots 0, 0.11, 0.72). The four-hour exposure is that of the protocol of the tests \citep{yamada85}. Mortality is interpolated linearly between tabulated temperatures and is extended beyond them only where the terminal value is 0 or 1. The two tables are mixed with the weight $n/500$, where $n$ is the number of the preceding 500 hourly air temperatures at or below 10~\degC{} at the onset of the episode. The count is the cold-hardiness index of \citet{ebel}, who used it to shift a critical temperature; its use as a weight between two tables is a construction of this model. Mortality is undefined, and no injury is assessed, when either table gives no value. For flushing buds the tables are the fractions of frozen buds after two hours at $-1.7$ to $-3.6$~\degC{} for three classes of bud length \citep{nakagawa}; they apply only when the bud length of a site is known, which was not the case in this study.

Each organ and episode receives one pseudo-random number between 0 and 1 from a hash of a seed, the organ identity and the onset of the episode; the organ dies when the number is below the largest mortality reached in the episode. A new leaf is a leaf that emerged in the current growing cycle; the leaves of the nursery tree have no cohort and are not assessed. Leaves use their solved temperature. Shoots and buds use air temperature, the trunk and root crown are not assessed, and roots have no temperature. A dead leaf has no gas exchange from the next hour and stays in the canopy geometry. A dead shoot stops its metabolism and removes the support of its leaves and reproductive sites.

\subsection{Forcing data}
The Namwon forcing is a set of gridded products requested for 33.277$^\circ$N, 126.704$^\circ$E \citep{power}: air temperature, relative humidity, precipitation and wind speed at 2~m from reanalysis \citep{gelaro2017}, and total and diffuse PAR, global, diffuse and upwelling shortwave radiation and downward and upward longwave irradiance from satellite-based products. No station record was used. Diffuse radiation was set equal to global radiation in 4,838 hours of 2015--2025 in which the reported diffuse component exceeded the global value. The grid cell behaves as a sea surface: between January 2015 and February 2017 its surface temperature did not fall below 7.8~\degC{} while air temperature fell to $-2.2$~\degC{}, the median wind speed at 2~m was 4.8~m~s$^{-1}$ (5th to 95th percentile 1.4 to 10.1~m~s$^{-1}$), and air temperature was below 0~\degC{} in 24 hours, all on 23 and 24 January 2016. During the two winter windows of this study the surface was on average 4.4 and 6.0~\degC{} warmer than the air, so that the upward longwave irradiance was 1.07 and 1.08 times black-body emission at air temperature. The Huangyan forcing is a regional proxy at 28.643$^\circ$N, 121.158$^\circ$E built from reanalysis \citep{era} and satellite-based radiation \citep{power}, stored on UTC+09:00.

{\footnotesize
\setlength{\tabcolsep}{3pt}
\begin{longtable}{@{}P{59mm}P{27mm}P{21mm}P{44mm}P{6mm}@{}}
\caption{\textbf{Parameters of \model{}~0.1.0.} Status: F, fitted in this study; M, measured on `Miyagawa Wase' in other trees or conditions; T, transferred from another cultivar, species or context; A, assumed; N, numerical setting. Values were checked against the cited sources where these could be read; the thresholds of \citet{phenology} were not re-examined in full text, and digitized values were not digitized again.}\label{tab:parameters}\\
\toprule
Parameter & Value & Unit & Source & \\
\midrule
\endfirsthead
\toprule
Parameter & Value & Unit & Source & \\
\midrule
\endhead
\bottomrule
\endfoot
\multicolumn{5}{@{}l}{\textit{Numerical settings and constant forcing}}\\
Maximum and minimum sub-step & 300; 0.01 & s & -- & N\\
Tolerance of the carbon and water ledgers per step & $10^{-8}$; $10^{-7}$ & g & -- & N\\
Bracket of phloem sugar concentration; scan points & 0--0.3; 17 & g g$^{-1}$; -- & -- & N\\
CO$_2$ mole fraction of the air & 420 & $\mu$mol mol$^{-1}$ & -- & A\\
Air pressure & 101.3 & kPa & -- & A\\
\multicolumn{5}{@{}l}{\textit{Radiation}}\\
Rays per waveband, direct and diffuse & 2,000; 2,000 & -- & -- & N\\
Sky patches of uniform radiance & 48 (4 $\times$ 12) & -- & -- & A\\
Photon content of PAR energy & 4.48 & $\mu$mol J$^{-1}$ & equal photons in 30 bands & A\\
Leaf reflectance; transmittance, 400--700~nm (band mean) & 0.096; 0.025 & -- & \citet{stuckens2009}, `Valencia' sweet orange, digitized; specular term 0.040 after \citet{bousquet2005} & T\\
Leaf reflectance and transmittance, 700--2,475~nm & 46 bands & -- & \citet{gausman1970}, orange leaf, digitized & T\\
\multicolumn{5}{@{}l}{\textit{Initial tree and architecture}}\\
Dry mass of the nursery tree & 76.0 & g & \citet{yano2018}, one-year-old potted trees & M\\
Partition: old leaves; old stem; trunk; root crown; roots & 11.4; 3.9; 13.9; 37.2; 9.6 & g & \citet{shimizu1976}, three-year-old potted trees, digitized and rescaled & M\\
Sugar; starch share of organ dry mass & 1.4--5.7; organ-specific & \% & \citet{shimizu1978}, digitized & M\\
Carbon fraction of leaf; stem; trunk dry mass & 0.435; 0.474; 0.476 & g g$^{-1}$ & \citet{nogueira2023}, sweet orange & T\\
Carbon fraction of root dry mass & 0.45 & g g$^{-1}$ & -- & A\\
Initial leaves; area per leaf; scion axis; nodes & 25; 31.4; 0.475; 25 & --; cm$^2$; m; -- & constructed & A\\
Leaf length-to-width ratio & 2.25 & -- & \citet{ko} & M\\
Area ceiling of a new leaf & 31.86 & cm$^2$ & ellipse of the blade dimensions of \citet{ko} & M\\
Leaf inclination to the axis; divergence angle & 60; 135 & degrees & code of \citet{boudon2020}; \citet{khan2008}, `Kinnow' mandarin & T\\
First flush: base temperature; thermal sum from planting & 7.6; 109 & \degC{}; \degC~d & budburst thresholds of \citet{phenology}, used as a proxy & M\\
Recurrent flush: base temperature; thermal sum & 9.0; 833 & \degC{}; \degC~d & \citet{cifuentes2017}, potted `Valencia' sweet orange & T\\
Shoot length; nodes (emergence before day 180; day 180--239; from day 240) & 0.195, 11; 0.246, 13; 0.126, 9 & m; -- & \citet{mizuta1998}, `Kuno' satsuma; day limits assumed & T\\
Branch insertion angle & 35--75 & degrees & \citet{okudai1994}, `Tsunokaori' tangor; distribution assumed & T\\
Initial share of target structural carbon of a new organ & 1/35 & -- & -- & A\\
Leaf expansion: base temperature; thermal span & 8; 150 & \degC{}; \degC~d & -- & A\\
Leaf structural carbon per area & 55 & g C m$^{-2}$ & from the initial inventory & A\\
Leaf life span; start of capacity decline & 730; 700 & d & -- & A\\
Growth windows of stems; roots; minimum daily mean temperature & 1 Mar--31 Oct; 1 Feb--30 Nov; 5 & --; --; \degC{} & -- & A\\
\multicolumn{5}{@{}l}{\textit{Leaf gas exchange}}\\
$V_{\mathrm{cmax},25}$; $J_{\max,25}$; $R_{d,25}$ & 43.21; 75.56; 1.77 & $\mu$mol m$^{-2}$ s$^{-1}$ & \citet{fan2026}, \textit{Citrus tachibana} & T\\
Marginal water cost $\lambda$ & 1,787 & mol mol$^{-1}$ & \citet{fan2026}, period median & T\\
Quantum efficiency $\alpha$ & 0.24 & mol mol$^{-1}$ & \citet{fan2026}, preset & T\\
Activation energy of $V_c$; $J_{\max}$ & 58,550; 29,680 & J mol$^{-1}$ & \citet{fan2026}, preset & T\\
Entropy term of $V_c$; $J_{\max}$; deactivation energy & 629.26; 631.88; 200,000 & J mol$^{-1}$ K$^{-1}$; J mol$^{-1}$ & \citet{fan2026}, preset & T\\
$K_{c,25}$; $K_{o,25}$; $\Gamma^*_{25}$ & 404.9; 278.4; 42.75 & $\mu$mol; mmol; $\mu$mol mol$^{-1}$ & -- & A\\
Activation energy of $K_c$; $K_o$; $\Gamma^*$ & 79,430; 36,380; 37,830 & J mol$^{-1}$ & -- & A\\
$Q_{10}$ of leaf respiration & 2.0 & -- & -- & A\\
Minimum stomatal conductance $g_{\min}$ & 0.01 & mol m$^{-2}$ s$^{-1}$ & numerical floor of \citet{fan2026} & T\\
Maximum stomatal conductance $g_{\max}$ & 0.6 & mol m$^{-2}$ s$^{-1}$ & -- & A\\
$\psi_{\mathrm{open}}$; $\psi_{\mathrm{close}}$ & $-0.4$; $-2.5$ & MPa & -- & A\\
\multicolumn{5}{@{}l}{\textit{Leaf energy balance}}\\
Leaf emissivity & 0.95 & -- & -- & A\\
Latent heat of vaporization & 2.45 & MJ kg$^{-1}$ & -- & N\\
Forced-convection coefficient; Grashof coefficient & 0.003; $1.6\times10^{8}$ & m s$^{-1/2}$; K$^{-1}$ m$^{-3}$ & \citet{leuning1995} & T\\
Heat diffusivity in free convection & $2.12\times10^{-5}$ & m$^2$ s$^{-1}$ & \citet{leuning1995}; source value $2.15\times10^{-5}$ & T\\
Tolerance; temperature bracket & $10^{-7}$; $-5$ to 49.85 & W m$^{-2}$; \degC{} & -- & N\\
\multicolumn{5}{@{}l}{\textit{Carbon pools and respiration}}\\
Carbon fraction of sugar and of fruit dry mass, $f_C$ & 0.4 & g g$^{-1}$ & -- & A\\
Sugar target $s^*$ of leaves; stems and roots & 0.15; 0.10 & g C g$^{-1}$ C & -- & A\\
Storage $k_s$; mobilization $k_m$ & 0.01; 0.02 & h$^{-1}$ & -- & A\\
Exchange conductance $G_i$ per structural carbon: leaf; stem; root & 5.0; 0.042; 0.050 & g h$^{-1}$ g$^{-1}$ C & -- & A\\
Concentration scale $M_i$ per structural carbon: leaf; stem; root & 4.0; 1.7; 3.0 & g g$^{-1}$ C & -- & A\\
Maintenance respiration at 20~\degC{}: stems; roots; $Q_{10}$ & $5\times10^{-5}$; $1\times10^{-4}$; 2 & h$^{-1}$; h$^{-1}$; -- & -- & A\\
Growth respiration $c_g$ & 0.25 & g C g$^{-1}$ C & -- & A\\
Potential growth of established stems; roots & $4.2\times10^{-5}$; $5.0\times10^{-5}$ & h$^{-1}$ & -- & A\\
\multicolumn{5}{@{}l}{\textit{Water transport and soil}}\\
Root and axial conductance per leaf area & 8,333 & g h$^{-1}$ MPa$^{-1}$ m$^{-2}$ & -- & A\\
Root-zone depth & 0.30 & m & -- & A\\
Ground area per tree & 6.9 & m$^2$ & \citet{yano2022}, spacing of greenhouse trees & T\\
Water content at $-0.03$~MPa; at $-1.5$~MPa & 0.492; 0.213 & m$^3$ m$^{-3}$ & \citet{jejuares2008}, volcanic-ash soils & T\\
Water content at saturation & 0.744 & m$^3$ m$^{-3}$ & \citet{park2020}, porosity & T\\
Limit of infiltration and drainage & 10.3 & mm h$^{-1}$ & \citet{parkkang2019}, saturated conductivity & T\\
Soil water potential in the Huangyan runs & $-0.03$ & MPa & -- & A\\
\multicolumn{5}{@{}l}{\textit{Flowering and fruit set}}\\
Flowers per 100 nodes: after early harvest; after customary harvest in two years & 97.6; 47.3 and 14.9 & -- & \citet{yahata}, `Okitsu Wase', 22--24-year-old trees & T\\
Start of floral development: base; thermal sum from 1 January & 7.6; 109 & \degC{}; \degC~d & \citet{phenology}; origin assumed & M\\
Full bloom: base; thermal sum & 6.9; 310.8 & \degC{}; \degC~d & \citet{phenology} & M\\
Relative thermal position of intermediate stages & 0.34; 0.55; 0.80 & -- & \citet{schneider}, sweet orange & T\\
Carbon per flower: retained; growth respiration; other respiration & 0.054; 0.015; 0.031 & g C & \citet{bustan}, grapefruit & T\\
Petal fall after opening & 3 & d & \citet{shiraishi1988} & T\\
Fruit set: first request after opening; last day after full bloom & 25; 27 & d & -- & A\\
Carbon requested at fruit set & 0.077 & g C & from the initial fruit and ovary masses & A\\
Initial fruit dry mass; water & 0.215; 0.839 & g & proxy after \citet{nii1980} & T\\
Harvest date & 25 November & -- & -- & A\\
\multicolumn{5}{@{}l}{\textit{Fruit water and dry-matter balance}}\\
Maximum active uptake $V_{\max}$ & 5.15 & mg g$^{-1}$ h$^{-1}$ & fitted to \citet{chen} & F\\
Scale of the transport clock $s$ & 0.025 & -- & fitted to \citet{chen}; not identified & F\\
Clock coefficient; $Q_{10}$; reference temperature & $1.69\times10^{-6}$; 1.4; 21 & h$^{-2}$; --; \degC{} & \citet{devisser}, tomato & T\\
Half-saturation $K_M$ & 0.08 & g g$^{-1}$ & \citet{fishman}, peach & T\\
Reflection coefficient $\sigma_p$ & 0.9 & -- & \citet{fishman} & T\\
Solute permeability $p_s$ & $3.6\times10^{-5}$ & g cm$^{-2}$ h$^{-1}$ & \citet{fishman} & T\\
Conductivities $L_x$, $L_p$ & 0.00972 & g cm$^{-2}$ bar$^{-1}$ h$^{-1}$ & \citet{fishman} & T\\
Area fractions $a_x$, $a_p$ & 0.0273 & -- & \citet{fishman} & T\\
Wall extensibility $\phi$; yield pressure $Y$ & 0.01; 5 & bar$^{-1}$ h$^{-1}$; bar & \citet{fishman} & T\\
Bulk modulus $\epsilon$ & 8 & MPa & -- & A\\
Surface area coefficient; exponent & 5.286; 0.6595 & cm$^2$ g$^{-0.66}$; -- & \citet{hikida2006}, `Kiyomi' tangor & T\\
Surface conductance to vapour $g_v$ & 32.7 & cm h$^{-1}$ & \citet{benyehoshua1985}, `Valencia' orange after harvest & T\\
Internal relative humidity $H_f$ & 0.98 & -- & \citet{benyehoshua1985,hikida2006} & A\\
Growth respiration $q_g$ (peach value 0.21) & 0.4 & g g$^{-1}$ & -- & A\\
Maintenance respiration $q_m$ at 293~K (peach value $1.31\times10^{-4}$); $Q_{10}$ & $3\times10^{-4}$; 2.0 & h$^{-1}$; -- & -- & A\\
Soluble fraction of dry mass $z_s$ (peach value 0.61) & 0.45 & g g$^{-1}$ & -- & A\\
Molar mass of sugar $M_s$ & 180 & g mol$^{-1}$ & -- & A\\
Background osmotic pressure of fruit; phloem & 1.0; 0.5 & bar & -- & A\\
Bulk density of fruit $\rho_f$ & 0.95 & g cm$^{-3}$ & -- & A\\
\multicolumn{5}{@{}l}{\textit{Fruit heat balance, rind-strain index and display}}\\
Shortwave reflectance; longwave emissivity of the peel & 0.63; 0.98 & -- & \citet{orangeoptics}, `Valencia' orange & T\\
Thermal conductivity of rind; pulp & 0.40; 0.58 & W m$^{-1}$ K$^{-1}$ & \citet{thermalorange}, orange & T\\
Specific heat of rind; pulp & 3,300; 3,661 & J kg$^{-1}$ K$^{-1}$ & \citet{thermalorange} & T\\
Density of rind; pulp & 800; 1,030 & kg m$^{-3}$ & \citet{thermalorange} & T\\
Rind share of fresh mass, 30 July to 4 November & 0.281 to 0.190 & -- & \citet{chen}, digitized & M\\
Surface cells; sub-steps per hour & 24; 4 & -- & -- & N\\
Adaptation time $\tau$; strain threshold & 24, 48, 72; 0.10 & h; -- & -- & A\\
Peel colour series (display only) & 130--222 & d after full bloom & \citet{mitalo}, `Aoshima' & T\\
\multicolumn{5}{@{}l}{\textit{Freeze injury}}\\
Mortality tables of leaves and shoots, November and January & Section~S2.12 & -- & \citet{yamada87} & M\\
Exposure before assessment: leaves and shoots; buds & 4; 2 & h & \citet{yamada85}; \citet{nakagawa} & M\\
Mortality tables of flushing buds & three bud-length classes & -- & \citet{nakagawa} & M\\
Thermal-history window; threshold temperature & 500; 10 & h; \degC{} & index of \citet{ebel}; use as a weight assumed & T\\
Lower limit of leaf temperature and gas-exchange equations & $-12$ & \degC{} & -- & A\\
\end{longtable}

}

\section{Supplementary Results}
\input{generated/supplementary_results}

{\footnotesize
\setlength{\tabcolsep}{3pt}
\begin{longtable}{@{}P{42mm}P{41mm}P{44mm}P{32mm}@{}}
\caption{\textbf{Published observations used for comparison (Table~4 of the main text).} None was used to set a parameter or to fit the model, except where noted. Values are as printed unless marked as figure readings. Dispersion is given as printed; where the source does not define it, it is marked n.d.}\label{tab:observations}\\
\toprule
Quantity & Observation & Material and conditions & Source and locator\\
\midrule
\endfirsthead
\toprule
Quantity & Observation & Material and conditions & Source and locator\\
\midrule
\endhead
\bottomrule
\endfoot
Share of fruit water output lost by transpiration, 71 days after full bloom & 19\% & Satsuma mandarin, cultivar not named; 17-year-old trees in a heated greenhouse; one 24-h budget & \citet{yano2012}, p.~196, Fig.~9\\
Share of xylem in the water input of the fruit & 30\% at 71 days after full bloom; 90\% as the mean of four days & Same trees and season; the two articles disagree & \citet{yano2012}, p.~196; \citet{yano2014}, Fig.~10\\
Share of fruit carbon output respired, 71 days after full bloom & 39\%; output is respiration plus dry-matter gain, and 14\% of the carbon input was fixed by the fruit itself (16\% in the Discussion of the source) & Same trees & \citet{yano2012}, p.~196, Fig.~9\\
Carbon retained per carbon retained plus respired, 30--120 days after full bloom & 0.62 & Same trees, control & \citet{yano2013}, Table~2\\
Fruit volume growth & 0.6~cm$^3$~d$^{-1}$ at 71 days; largest 1.06~cm$^3$~d$^{-1}$ at 100 days after full bloom & Same trees; mean of three plants & \citet{yano2012}, p.~194, Fig.~7\\
Shrinkage of fruit in the daytime & about 1.0~cm$^3$ at 71 days after full bloom (figure reading); growth positive through the whole day only at 60 days & Same trees & \citet{yano2012}, Fig.~8; \citet{yano2014}, p.~170\\
Predawn xylem water potential & $-0.73\pm0.02$~MPa at 71 days; $-0.79\pm0.04$~MPa for 50--120 days after full bloom (dispersion n.d.) & Same trees; pressure chamber & \citet{yano2012}, p.~194; \citet{yano2014}, p.~167\\
Fruit at harvest & $104.4\pm10.1$~g; $11.3\pm0.1$~$^\circ$Brix; $2.70\pm0.21$~kg fruit per m$^2$ leaf area (SE, $n\geq3$) & Same trees, control, 180 days after full bloom & \citet{yano2013}, Table~1\\
Leaf area per leaf dry mass & 0.0081~m$^2$~g$^{-1}$ (123~g~m$^{-2}$) & Same trees, after harvest & \citet{yano2013}, Table~1, footnote\\
Fruit mass; diameter; soluble solids & $87.60\pm13.73$~g, 58.45~mm, 9.38~$^\circ$Brix (2021); $98.94\pm29.29$~g, 62.32~mm, 9.41~$^\circ$Brix (2022); dispersion n.d. & `Miyagawa Wase', Seogwipo, Jeju; tree age not stated & \citet{ko}, Tables~1 and~2\\
Daily maximum fruit surface temperature minus daily maximum air temperature & 10.2~\degC{} on average; 11.2~\degC{} for fruit of at least 40~mm & `Sakikubo Wase', detached and fully exposed fruit, Tsukuba; days with at least 10~MJ~m$^{-2}$ & \citet{konno2024}, pp.~59--60\\
Cumulative drop of young fruit & 69.9\% in the control, relative to the fruit present 17 days after full bloom; rapid until day 27 & `Miyagawa Wase', two-year-old potted trees, five leaves per fruit after thinning; $n=2$ & \citet{sato2020}, p.~21, Fig.~2-3\\
Predawn leaf water potential & $-0.9$ to $-4.0$~MPa on six dates from 12 September to 17 November (psychrometer; dispersion n.d.) & `Miyagawa Wase', about 20-year-old trees, Namwon, Jeju, 2022, control & \citet{kang}, Table~1\\
Turgor of juice sacs before dawn & 1.6~MPa on 12 September, 0.4--0.5~MPa from 10 October & Same trees & \citet{kang}, Table~2\\
Soluble solids at harvest & 11.05~$^\circ$Brix & Same trees, control, 26 November & \citet{kang}, Table~3\\
Fruit cracking & onset 110--150 days after full bloom; incidence 5.39, 13.6 and 28.57\% in three orchards & `Miyagawa Wase', 15- to 20-year-old trees, Linhai, Zhejiang & \citet{li2025}, pp.~5 and~7\\
Leaves per fruit used as the thinning standard & 25--30 for early satsuma mandarin & Statement of practice in Japan & \citet{tachibana2004}, p.~150\\
Fruit dry mass and fruit load & about 28~g at the lightest and 17~g at the heaviest fruit load; 1.0--1.1~kg fruit per m$^2$ leaf area and about 120~g per fruit at 40--60 leaves per fruit & `Miyagawa Wase', 16 five-year-old field trees with 35 to 744 leaves per fruit (range from a figure reading), not thinned & \citet{hirano1975}, pp.~99, 101 and~103\\
Fruit dry and fresh mass on five dates (calibration data, not independent) & Fig.~2 of the main text & `Miyagawa Wase', 22-year-old trees, Huangyan, 2000; fruit number and error bars n.d. & \citet{chen}, Fig.~1\\
\end{longtable}
}

\bibliographystyle{plainnat}
\bibliography{references}